\documentclass[longauth]{aa}

\usepackage{graphicx}
\usepackage{txfonts}
\usepackage{amsmath}
\usepackage{textcomp, gensymb}
\usepackage{hyperref}
\usepackage{threeparttable}
\usepackage{booktabs}
\usepackage{color}
\usepackage{placeins}
\usepackage{multirow}
\usepackage{lastpage}
\usepackage{flafter} 
\usepackage{float}
\usepackage{subcaption}
\usepackage{lipsum}  
\usepackage{pdflscape}
\usepackage{orcidlink}
\usepackage{tabularx}

\usepackage{natbib}
\bibpunct{(}{)}{;}{a}{}{,}

\hypersetup{
  colorlinks=true,
  linkcolor=blue,
  citecolor=blue,
  urlcolor=blue}

\begin{document}

    \title{Sensitivity of single-line NIR activity indices in cool stars using HARPS and NIRPS simultaneous observations}

    \titlerunning{NIR activity indices in cool stars using HARPS and NIRPS}

   \authorrunning{Monteiro et al.}

\author{Telmo~Monteiro\inst{1,2}\orcidlink{0000-0001-8991-4615}\corrauth{telmo.monteiro@astro.up.pt},
João~Gomes~da~Silva\inst{1}\orcidlink{0000-0001-8056-9202},
Elisa~Delgado-Mena\inst{3,1}\orcidlink{0000-0003-4434-2195},
Nuno~C.~Santos\inst{1,2}\orcidlink{0000-0003-4422-2919},
Pierre~Larue\inst{4}\orcidlink{0009-0005-1139-3502},
Lucile~Mignon\inst{5,4},
Xavier~Delfosse\inst{4}\orcidlink{0000-0001-5099-7978},
Yolanda~G.~C.~Frensch\inst{1,5}\orcidlink{0000-0003-4009-0330},
Nicola~Nari\inst{6,7,8},
Neil~J.~Cook\inst{9}\orcidlink{0000-0003-4166-4121},
Ana~Soldevilla\inst{3}\orcidlink{0009-0005-9076-5094},
Khaled~Al~Moulla\inst{1,5}\orcidlink{0000-0002-3212-5778},
Charles~Cadieux\inst{5,9}\orcidlink{0000-0001-9291-5555},
Alejandro~Su\'arez~Mascare\~no\inst{7,8}\orcidlink{0000-0002-3814-5323},
Atanas~K.~Stefanov\inst{7,8}\orcidlink{0000-0002-6059-1178},
Thierry~Forveille\inst{4}\orcidlink{0000-0003-0536-4607},
Ares~Osborn\inst{4,10,11}\orcidlink{0000-0002-5899-7750},
Nicole~Gromek\inst{10}\orcidlink{0009-0000-1424-7694},
Bennett~Neil~Skinner\inst{10,12}\orcidlink{0009-0000-9731-2462},
\'Etienne~Artigau\inst{9,15}\orcidlink{0000-0003-3506-5667},
Susana~C.~C.~Barros\inst{1,2}\orcidlink{0000-0003-2434-3625},
Fran\c{c}ois~Bouchy\inst{5}\orcidlink{0000-0002-7613-393X},
Bruno~L.~Canto Martins\inst{14}\orcidlink{0000-0001-5578-7400},
Ryan~Cloutier\inst{10}\orcidlink{0000-0001-5383-9393},
Eduardo~Cristo\inst{1},
Jose~Renan~De~Medeiros\inst{14}\orcidlink{0000-0001-8218-1586},
Ren\'e~Doyon\inst{9,15}\orcidlink{0000-0001-5485-4675},
Xavier~Dumusque\inst{5}\orcidlink{0000-0002-9332-2011},
Jonay~I.~Gonz\'alez Hern\'andez\inst{7,8}\orcidlink{0000-0002-0264-7356},
Francesco~Pepe\inst{5}\orcidlink{0000-0002-9815-773X},
Gregg~Wade\inst{16,17},
Pedro~Branco\inst{2,1}\orcidlink{0009-0007-5130-5188},
Romain~Allart\inst{9}\orcidlink{0000-0002-1199-9759},
Roseane~de~Lima Gomes\inst{9,14}\orcidlink{0000-0002-2023-7641}, 
Dasaev~O.~Fontinele\inst{14}\orcidlink{0000-0002-3916-6441},
Melissa~J.~Hobson\inst{4,10}\orcidlink{0000-0002-5945-7975},
Gaspare~Lo~Curto\inst{13}\orcidlink{0000-0002-1158-9354},
Lison~Malo\inst{9,15}\orcidlink{0000-0002-8786-8499},
L\'ena~Parc\inst{5}\orcidlink{0000-0002-7382-1913},
Avidaan~Srivastava\inst{9}\orcidlink{0009-0009-7136-1528},
Sergio~Turrado\inst{3}\orcidlink{0009-0009-1813-9880},
Joost~P.~Wardenier\inst{18,9}\orcidlink{0000-0003-3191-2486},
Drew~Weisserman\inst{10}\orcidlink{0000-0002-7992-469X}}

\institute{
\inst{1}Instituto de Astrof\'isica e Ci\^encias do Espa\c{c}o, Universidade do Porto, CAUP, Rua das Estrelas, 4150-762 Porto, Portugal\\
\inst{2}Departamento de F\'isica e Astronomia, Faculdade de Ci\^encias, Universidade do Porto, Rua do Campo Alegre, 4169-007 Porto, Portugal\\
\inst{3}Centro de Astrobiolog\'ia (CAB), CSIC-INTA, Camino Bajo del Castillo s/n, 28692 Villanueva de la Ca\~nada, Madrid, Spain\\
\inst{4}Univ. Grenoble Alpes, CNRS, IPAG, F-38000 Grenoble, France\\
\inst{5}Observatoire de Gen\`eve, D\'epartement d’Astronomie, Universit\'e de Gen\`eve, Chemin Pegasi 51, 1290 Versoix, Switzerland\\
\inst{6}Light Bridges S.L., Observatorio del Teide, Carretera del Observatorio, s/n Guimar, 38500, Tenerife, Canarias, Spain\\
\inst{7}Instituto de Astrof\'isica de Canarias (IAC), Calle V\'ia L\'actea s/n, 38205 La Laguna, Tenerife, Spain\\
\inst{8}Departamento de Astrof\'isica, Universidad de La Laguna (ULL), 38206 La Laguna, Tenerife, Spain\\
\inst{9}Institut Trottier de recherche sur les exoplan\`etes, D\'epartement de Physique, Universit\'e de Montr\'eal, Montr\'eal, Qu\'ebec, Canada\\
\inst{10}Department of Physics \& Astronomy, McMaster University, 1280 Main St W, Hamilton, ON, L8S 4L8, Canada\\
\inst{11}Department of Physics, The University of Warwick, Gibbet Hill Road, Coventry, CV4 7AL, UK\\
\inst{12}Origins Institute, McMaster University, 1280 Main St W, Hamilton, ON, L8S 4L8, Canada\\
\inst{13}European Southern Observatory (ESO), Av. Alonso de Córdova 3107,  Casilla 19001, Santiago de Chile, Chile\\
\inst{14}Departamento de F\'isica Te\'orica e Experimental, Universidade Federal do Rio Grande do Norte, Campus Universit\'ario, Natal, RN, 59072-970, Brazil\\
\inst{15}Observatoire du Mont-M\'egantic, Qu\'ebec, Canada\\
\inst{16}Department of Physics, Engineering Physics, and Astronomy, Queen’s University, 99 University Avenue, Kingston, ON K7L 3N6, Canada\\
\inst{17}Department of Physics and Space Science, Royal Military College of Canada, 13 General Crerar Cres., Kingston, ON K7P 2M3, Canada\\
\inst{18}Space Research and Planetary Sciences, Physics Institute, University of Bern, Gesellschaftsstrasse 6, 3012 Bern, Switzerland\\
}

   \date{Received 10 July 2026 / Accepted dd December 2026}

  \abstract
   {}
   {The increased use of high-resolution near-infrared (NIR) spectrographs and exoplanet searches around very low-mass stars creates a need for reliable NIR stellar activity indicators.
   We compiled 23 NIR spectral lines previously studied as stellar activity tracers, along with one new line. We then reassessed their diagnostic capability, comparing our results with the literature.}
   {We analyzed simultaneous HARPS and NIRPS observations of 20 late K- and early to late M-dwarf stars. Activity indices were computed for optical lines (H$\alpha$ and \ion{Na}{i} D) and for several NIR lines compiled from the literature using \texttt{ACTIN}, adopting the optical indices and the full width at half maximum (FWHM) of the NIRPS cross correlation function (CCF) as reference activity indicators. We investigated correlations with these reference indicators and tried to retrieve the stellar rotation period, exploring the impact of different bandpass definitions, including fixed and central bandpasses optimized star-by-star.}
   {Using fixed bandpasses, no NIR index showed strong correlations with the reference indicators in more than 35\% of the stars (7 out of 20), nor recovered the rotation period in more than 26\% (5 out of 19). Optimizing the central bandpass star by star raises these maxima to 55\% (\ion{Fe}{i} $\lambda$11\,693\,{\AA}) and 37\% (\ion{Mn}{i} $\lambda$12\,903\,{\AA}), with \ion{K}{i} $\lambda$12\,526\,{\AA}) also performing well.   
   The performance of individual indices is found to depend on stellar parameters, activity level, and data quality. Most importantly, no single NIR index traced activity in more than 55\% of the sample. Using the knowledge acquired, we built {\tt AMATERASU}, a new tool to compute activity indices.}
   {This work demonstrates that NIR activity indices can provide valuable information on stellar activity when appropriately optimized, but their applicability is strongly context-dependent. The results emphasize the importance of tailored bandpass definitions and provide some guidelines for the use of NIR activity indicators from an observational point of view.}

        
   \maketitle

\section{Introduction}

Stellar activity is a major challenge in the detection of exoplanets using radial velocities (RVs). Activity-driven phenomena can introduce RV signals with magnitudes similar to and above those produced by Earth-like planets \citep[e.g.,][]{1995ApJ...438..269B,2000A&A...361..265S,GomesdaSilva2012,2017MNRAS.468.4772S}, potentially leading to false or ambiguous detections 
\citep[e.g.,][]{2010A&A...513L...8F,2013AN....334..616H,2013ApJ...770..133H,2014A&A...566A..35S,2015ApJ...805L..22R,2023A&A...674A.110C}.
Stellar rotation causes surface features to appear in and out of view, leading to non-planetary periodic signals in RV measurements. 
When these features (e.g., spots, faculae) move across the projected stellar disk, they deform spectral line profiles due to the flux effect \citep[e.g.,][]{2010A&A...512A..38L,2013A&A...551A.101M,2014ApJ...796..132D} and local inhibition of convection \citep[e.g.,][]{2011A&A...533A..44L,2012MNRAS.419.3147A}, affecting RV measurements \citep[e.g.,][]{1997ApJ...485..319S,2024MNRAS.534..231D}.

One of the most reliable ways to distinguish between activity and planetary signals is to monitor activity indicators. 
A signal detected at the same period in the RVs and in activity indicators is often attributed to the stellar atmosphere, but genuine planetary signals can coincide with activity periods \citep[e.g.,][]{2003A&A...406..373S,2025A&A...702A..32H,2026A&A...706A.278L}.
In such cases, the RV and activity signals are entangled, making it difficult to reliably determine the RV amplitude and thus the planet mass. 
To trace the stellar activity, different methods are currently used. For example, one can examine the variability in the cross-correlation function (CCF) parameters, such as the full width at half-maximum (FWHM), contrast, and bisector inverse slope (BIS). 
These parameters may be affected by stellar activity, especially by deformations caused by rotating active regions, and are therefore used as activity indicators 
\citep{Queloz2001,2010A&A...513L...8F,2010A&A...511A..54S}. 
Recent studies have analyzed the effects of activity across many spectral features, as it may affect different lines in different ways that CCFs cannot capture. These studies have investigated how individual line profile properties are altered by activity signals \citep{2017MNRAS.468L..16T,2018AJ....156..180W,2019AJ....158..210N,2022A&A...664A..34A,2024A&A...683A.106A} or ven measured stellar disk-averaged temperature variations \citep[d{\em Temp},][]{2024AJ....168..252A}. 

The use of individual lines (or doublets and triplets) as proxies for stellar activity is common practice. In the optical, the \ion{Ca}{ii} H\&K lines are among the best-established indicators \citep{1984ApJ...279..763N,1991ApJ...375..722S,2015MNRAS.452.2745S}. For cooler stars, the H$\alpha$ $\lambda$6\,563\,{\AA} line is commonly used \citep{Kurster2003,Mayor2009,GomesdaSilva2011}. The \ion{Na}{i} D doublet is another set of resonance lines proposed as stellar activity tracers in cool stars \citep[M dwarfs, e.g.,][]{2007MNRAS.378.1007D,GomesdaSilva2011,Robertson2013}, as well as the \ion{He}{i} D3 triplet \citep{GomesdaSilva2011,2025ApJ...994..104E}.

Studies of near-infrared (NIR) individual lines as activity indicators, besides the \ion{Ca}{ii} triplet \citep[IRT, e.g.,][]{Fuhrmeister2019,Schofer2019}, are more scarce. The first to be studied was the chromospheric \ion{He}{i} triplet $\lambda$10\,833\,{\AA}, proposed as a solar activity proxy \citep{Vaughan1968,Zirin1982,Shcherbakov1996,Kozlova2003}. It was observed in emission during M dwarf flares \citep{Schmidt2012}, but its correlation with other indicators remains debated \citep{Schofer2019,Fuhrmeister2019,Fuhrmeister2020}, as does whether it follows rotational modulation \citep{Cortes-Zuleta2023}. The promise of the hydrogen Pa$\beta$ $\lambda$12\,822\,{\AA} line was shown through theoretical modeling \citep{ShortDoyle1998} and observations in emission during M dwarf flares \citep{Schmidt2012}. \cite{Schofer2019} found no clear correlation between Pa$\beta$ and other indicators, but \cite{Fuhrmeister2023} identified a positive correlation with H$\alpha$ for stars with H$\alpha$ in emission and an anti-correlation for H$\alpha$ in absorption. The \ion{K}{i} doublet at 12\,436\,{\AA} and 12\,526\,{\AA} was found to be significantly less sensitive to chromospheric variability than H$\alpha$, but sensitive to photospheric magnetic field variations \citep{Fuhrmeister2022,Terrien2022}. Its bluer line was found to be sensitive to stellar rotation periods for some \citep{Terrien2022}, but not all, targets \citep{Cortes-Zuleta2023}. \cite{GomesdaSilva2025} performed a blind search for the most activity-sensitive spectral lines in the spectra of two M dwarfs. They identified hundreds of spectral lines and highlighted 17 capable of recovering the stellar rotation period of both stars, including the \ion{K}{i} lines. Additional lines were also studied, including the \ion{Ti}{i} $\lambda$10\,499\,{\AA}, \ion{Fe}{i} $\lambda$11\,692\,{\AA} and \ion{Al}{i} $\lambda$13\,154\,{\AA} lines \citep{Cortes-Zuleta2023}. The results for \ion{Ti}{i} and \ion{Fe}{i} matched those of \ion{He}{i} and \ion{K}{i}, while \ion{Al}{i} was the only line showing modulation with a period close to the stellar rotation. The \cite{GomesdaSilva2025} short-list includes another 15 lines not present in previous studies. Overall, no NIR line consistently traced stellar activity across all stars analyzed in any study.

M dwarf stars account for roughly 75\% of the stellar population in the Sun's vicinity \citep{2021A&A...650A.201R,Henry2024}. Due to their lower masses, radii, and luminosity, an orbiting planet induces a higher-amplitude signal than on larger stars. Their lower effective temperatures additionally result in closer habitable zones \citep{1993Icar..101..108K,2013ApJ...765..131K}. Given the high occurrence rate of Earth-like planets around M dwarfs \citep{Bonfils2013,Dressing2015,2025A&A...700A.146M,2025A&A...696A.101K} and their dominance of the stellar population, a significant fraction of small exoplanets likely orbit these stars. However, while finding Earth-like planets in their habitable zones is easier than in earlier spectral types, M dwarfs are often magnetically active and some display large spot coverage and frequent flaring events \citep{Schmidt2014,Tilley2019,Yamashiki2019,2025A&A...698A.180G}. Their magnetic activity manifests across a wide range of timescales, from long-term activity cycles to rotationally modulated signals. The latter are the dominant source of short-term RV jitter and the primary focus of this work.

M dwarfs are faint in the optical, making precise RV extraction difficult with optical spectrographs. However, they emit most of their light in the NIR.
Thus, instruments operating in this regime have recently increased for exoplanet detection and characterization (e.g., HPF, \citealp{2012SPIE.8446E..1SM}; CARMENES, \citealp{2014SPIE.9147E..1FQ}; SPIRou, \citealp{2020MNRAS.498.5684D}; NIRPS, \citealp{Bouchy2025}). Still, NIR spectral lines are less well-identified and characterized as stellar activity indicators than optical lines.
We analyzed the sensitivity to stellar activity of a set of 24 NIR lines using a sample of 20 M and late K stars observed with the High-Accuracy Radial-velocity Planet Searcher (HARPS) and the Near-infrared Planet Searcher (NIRPS) spectrographs, cataloging the applicability ranges of each NIR line.

This article is structured in the following manner.
In Sect. \ref{section:section_2}, we describe the HARPS and NIRPS data, the activity indicators to be used, and the stellar parameters. In Sect. \ref{section:section_3}, we present the methodology to compute the activity indices and the activity sensitivity metrics, as well as a preliminary analysis of the known indicators used. We discuss the performance of the NIR lines in Sect. \ref{section:section_4}. A description of a new activity index calculator code is presented in Sect. \ref{section:section_5}. We conclude our findings in Sect. \ref{section:section_6}.

\section{Observations and data}
\label{section:section_2}

\subsection{NIRPS and HARPS spectroscopy}

We used spectra obtained simultaneously with the NIRPS \citep{Bouchy2025} and HARPS
\citep{2003Msngr.114...20M} spectrographs, both installed on the ESO 3.6 m telescope, located at the La Silla Observatory in Chile. 
NIRPS is a NIR (0.97–1.81 $\mu$m), fiber-fed, stabilized, high-resolution (R $\sim$ 75 200 in its high-efficiency mode, HE) echelle spectrograph assisted by adaptive optics. It is capable of achieving RVs with a precision better than 1 m s$^{-1}$ \citep[e.g.,][]{2025A&A...700A..11S} and can operate either independently or simultaneously with HARPS. Its main design goal is to detect and characterize planetary systems around M dwarfs, incorporating a blind RV survey, transit follow-up observations, and transit/emission spectroscopy.
HARPS is an optical (0.38–0.69 $\mu$m), fiber-fed, stabilized high-resolution echelle spectrograph (R $\sim$ 85 000 in high efficiency mode, EGGS, and R $\sim$ 115 000 in High Accuracy Mode, HAM), capable of achieving an RV precision better than 1 m s$^{-1}$. 

We selected 20 stars observed as part of the Work
Package one (WP1) of the NIRPS consortium guaranteed
time of observation (GTO), devoted to a blind RV search for planets, spanning a spectral range from K7 V to M6 V. 
These stars were chosen based on having at least 20 observations and showing rotation modulation in reference activity indicators such as CCF FWHM, H$\alpha$, and \ion{Na}{i} D, as analyzed visually in DACE\footnote{The Data \& Analysis Center for Exoplanets (DACE) is a facility at the University of Geneva (CH) dedicated to the visualization, exchange, and analysis: \url{https://dace.unige.ch}.}. 
The observation log is presented in Table \ref{tab:obs_log}. 
All NIRPS observations were carried out in HE mode and reduced with the NIRPS Data Reduction Software ({\tt DRS}) \citep{Bouchy2025}.
HARPS observations are split between the EGGS and HAM modes, depending primarily on the $V$-band magnitude of the star.
We utilized both the order-merged and order-by-order telluric-corrected spectra provided by the {\tt DRS} and obtained from DACE. 
The CCF provided by the {\tt DRS} was computed using a weighted cross-correlation algorithm \citep{1996A&AS..119..373B,2002A&A...388..632P} applied to the spectra with a numerical mask sampled at the instrument's pixel scale. 
Telluric absorption and emission lines were corrected by the {\tt DRS}, following the models outlined by \cite{2022A&A...666A.196A} and  \cite{2026A&A...714A.123S}.

\subsection{Choice of activity indicators}

As reference anchors for activity level and variability, we used known optical activity indicators (activity proxies most commonly used for M dwarfs), like H$\alpha$ and the \ion{Na}{i} D, along with CCF parameters given by the HARPS and NIRPS {\tt DRS}. We did not use the \ion{Ca}{ii} H\&K and \ion{He}{i} D3 lines, as the former suffers from very low signal-to-noise ratio (S/N), and neither recovered the stellar rotation period for any star in this work.

The goal of this paper is to explore new NIR lines as possible reliable activity indicators. As such, we compiled indicators from the literature that had already been studied to some degree.

Previous works had already proposed several potential activity proxies in the NIR and the optical. 
On top of those, we included \ion{Mg}{i} $\lambda$11\,831\,{\AA} line, as this element works well as an activity indicator in the optical \citep[e.g.,][]{Sasso2017,Yamashita2024}. 
We only used one \ion{Mg}{i} line, as it was the only one that we found with no telluric correction residuals, nor blends with other stellar lines.
The two reddest lines of the \ion{He}{i} triplet were collapsed into a single index by averaging the line positions because they are insufficiently resolved by NIRPS.
The resulting list includes 24 spectral lines, as seen in Table \ref{tab:activity_indicators}.

For unknown reasons, the line centers of \ion{Fe}{i} (b) and \ion{Cr}{i} did not match perfectly with the observations (difference around 0.2\,{\AA}), so we recomputed them by fitting a Lorentzian profile to a coadded spectrum of Gl 551, given it has the highest number of observations and highest signal-to-noise ratio.

\begin{table}[h]
\centering
\caption{Optical and NIR spectral lines studied in this work.}
\label{tab:activity_indicators}
\begin{tabular}{lllll}
    \hline 
    \hline
Regime                   & Line center [{\AA}] & Species   & Index                               & Reference \\ \hline
\multirow{3}{*}{Optical} & 6564.621                               & H$\alpha$ & H$\alpha$                  & a, b, c, d              \\
                         & 5897.554                                & \ion{Na}{i} D    & \multirow{2}{*}{\ion{Na}{i}}     & \multirow{2}{*}{c, e, f}              \\
                         & 5891.582                               & \ion{Na}{i} D    &                                     &               \\ \hline
\multirow{18}{*}{NIR}    &  9790.368  & \ion{Ti}{i}  & \ion{Ti}{i} (a)  &  g \\
& 10 433.372 &  ...  & U10 & g  \\
&  10 498.989                              & \ion{Ti}{i}      & \ion{Ti}{i} (b)                     & h          \\
                         & 10 831.866                              & \ion{He}{i}      & \ion{He}{i} (a)                     & \multirow{2}{1cm}{\raggedright%
  \begin{tabular}[c]{@{}l@{}}
    h, j, k, l, \\
    m, n, o, p
  \end{tabular}%
}             \\
                         & 10 833.347                              & \ion{He}{i}      & \ion{He}{i} (bc)                    &               \\
    &   10 908.700 & \ion{Cr}{i} & \ion{Cr}{i} & g \\
    &  11 641.442 & \ion{Fe}{i} & \ion{Fe}{i} (a) & g \\
                         & 11 693.408                              & \ion{Fe}{i}      & \ion{Fe}{i} (b)                     & h \\
                         & 11 772.862                              & \ion{K}{i}       & \ion{K}{i} (a)                     & g  \\
                         & 11 786.493                              & \ion{Fe}{i}      & \ion{Fe}{i} (c)                     & g          \\
                         & 11 831.409                              & \ion{Mg}{i}      & \ion{Mg}{i}                     & ...              \\
                         & 11 887.328                              & \ion{Fe}{i}      & \ion{Fe}{i} (d)                    & g          \\
                         & 12 435.647                              & \ion{K}{i}       & \ion{K}{i} (b)                      & g, h, q, r         \\
                         & 12 525.544                              & \ion{K}{i}       & \ion{K}{i} (c)                     & g, q          \\
                         & 12 821.570                               & Pa$\beta$ & Pa$\beta$                & m, n, o, t              \\
                         & 12 825.181                              & \ion{Ti}{i}      & \ion{Ti}{i} (c)                     & g          \\
                         & 12 903.289                              & \ion{Mn}{i}      & \ion{Mn}{i} (a)                    & g          \\
                         & 13 154.345                              & \ion{Al}{i}      & \ion{Al}{i}                     & h              \\
                         & 13 322.609                              & \ion{Mn}{i}      & \ion{Mn}{i} (b)                     & g          \\
                         & 15 061.205                              & \ion{Ca}{i}      & \ion{Ca}{i}                     & g          \\
            & 15 339.017 & \ion{Ti}{i} & \ion{Ti}{i} (d) & g \\
            & 15 792.876 & ... & U15 & g \\
            & 16 062.960 & ... & U16 & g \\
                         & 17 701.335                              & ...      & U17                     & g             \\ \hline
\end{tabular}
\begin{minipage}{\linewidth}
\small
\vspace{0.1cm}
\textbf{Notes.} 
References: (a) \cite{Kurster2003}, (b) \cite{Mayor2009}, (c) \cite{GomesdaSilva2011}, (d) \cite{GomesdaSilva2022},
(e) \cite{Desort2007}, (f) \cite{Robertson2013}, 
(g) \cite{GomesdaSilva2025}, (h) \cite{Cortes-Zuleta2023}, 
(i) \cite{Vaughan1968}, (j) \cite{Zirin1982},
(k) \cite{Shcherbakov1996}, (l) \cite{Kozlova2003}, (m) \cite{Schmidt2012},
(n) \cite{Schofer2019}, (o) \cite{Fuhrmeister2019}, (p) \cite{Fuhrmeister2020},
(q) \cite{Fuhrmeister2022}, (r) \cite{Terrien2022}, (s) \cite{ShortDoyle1998},
(t) \cite{Fuhrmeister2023}.
The line center wavelengths are given in vacuum.
Regarding the index identifier: for lines of the same species we attributed a letter to differentiate them. Unidentified lines were named ``U'' followed by the first two digits of the line center.
\end{minipage}
\end{table}

\subsection{Stellar parameters}
\label{subsection:stellar_params}

\begin{figure}[t!]
    \centering
    \includegraphics[width=\linewidth]{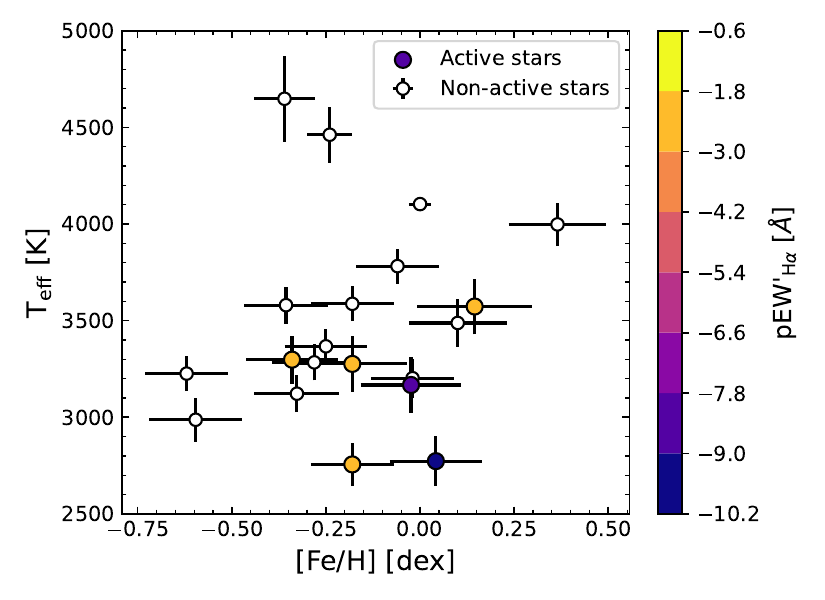}
    \caption{Stellar $T_\text{eff}$ as a function of [Fe/H]. Only active (pEW(H$\alpha$) < $-$0.6\,{\AA}) stars were colored, for visualization purposes.}
    \label{fig:stellar_parameters}
\end{figure}

To compute the stellar parameters of the stars in the sample, like the effective temperature, metallicity, and pseudo-equivalent width of the H$\alpha$ line (pEW(H$\alpha$)), we work from an order-merged master spectrum for each star and each instrument, either to feed the tools used (\texttt{ODUSSEAS}, Sect. \ref{subsection:stellar_params}, and \texttt{ARES}, Sect. \ref{subsection:indices_params} and Appendix \ref{appendix:appendix_c}) or to compute the pEW(H$\alpha$). 
These master spectra consist of high S/N co-added spectra from the available observations, using \texttt{specutils} \citep{2024zndo..14042033E}. 

As a measure of the stellar activity level, we used the pEW(H$\alpha$) of the HARPS master spectra. We computed it as
\begin{equation}
    pEW  = \sum_i^N \left( 1 - \frac{F_{\lambda_i}}{F_0} \right) \delta\lambda,
\label{eq:pEW}
\end{equation}
where $F_\lambda$ is the flux in the spectral line window (1.6\,{\AA}), $F_0$ is the median of the median fluxes in the reference continuum bands, and $\delta\lambda$ is the median wavelength step in the spectral line window. As in \cite{Fuhrmeister2022}, we defined the star as H$\alpha$ active if pEW < $-$0.6\,{\AA}.
Six stars in our sample were considered to be H$\alpha$ active (see Table \ref{tab:stellar_params}).

We used \texttt{ODUSSEAS} to estimate $T_\text{eff}$ and [Fe/H] for all stars in our sample, except for Gl 707, Gl 496.1, and Gl 550.3 , whose literature $T_\text{eff}$ values fall above the 4000 K applicability limit of the tool. For these three stars, we instead adopted the stellar parameters available in SWEET-Cat\footnote{\url{https://sweetcat.iastro.pt}} \citep{2013A&A...556A.150S,2021A&A...656A..53S,2024A&A...691A..53S}, a catalog of parameters for planet-hosting stars detected via radial velocity, transit, and astrometry methods, as listed in The Extrasolar Planets Encyclopaedia.
\texttt{ODUSSEAS}\footnote{\url{https://github.com/AlexandrosAntoniadis/ODUSSEAS}} is a machine-learning tool \citep{2020A&A...636A...9A, 2024A&A...690A..58A} that derives $T_\text{eff}$ and [Fe/H] from stellar spectra. We provided it with the coadded HARPS spectra, which it convolved to a resolution of R $\sim$ 115 000. We followed the recommended configuration from \cite{2024A&A...690A..58A}, adopting interferometric $T_\text{eff}$ scales as the reference and a ridge regression model, with total budget errors taken as the uncertainties.

Figure \ref{fig:stellar_parameters} shows the distribution of $T_\text{eff}$, [Fe/H], and pEW(H$\alpha$), ranging in $T_\text{eff}$ between 2728 and 4648 K and in [Fe/H] between $-$0.64 and 0.39 dex.
The rotation periods found in the literature are reported in Table \ref{tab:prot_lit}.
No literature values were found for GJ 3618, so we did not include this star in the $P_\text{rot}$ analysis of this work.
Among the other nineteen stars, we have six rapid rotators ($P_\text{rot} < $ 10 d) and six slow rotators ($P_\text{rot} > $ 50 d). The six rapid rotators are not all the six stars classified as H$\alpha$ active: Gl 643 is an H$\alpha$ inactive fast rotator, whereas Gl 551 is an H$\alpha$ active slow rotator.
Stellar parameters are listed in Table \ref{tab:stellar_params}.

\section{Methods and known indicators}
\label{section:section_3}

To assess the sensitivity of NIR spectral lines to stellar activity, it is important to validate our analysis tools and metrics on well-established activity indicators. 
These known indicators include indices previously used for M dwarfs, like those based on the H$\alpha$ and \ion{Na}{i} lines \citep{GomesdaSilva2011,GomesdaSilva2025}, as well as CCF parameters (FWHM, contrast, and BIS SPAN) \citep{Queloz2001,GomesdaSilva2012,GomesdaSilva2025} for both HARPS and NIRPS spectra.

\subsection{Activity indices computation and sensitivity metrics}

\begin{figure}[t!]
    \centering
    \includegraphics[width=\linewidth]{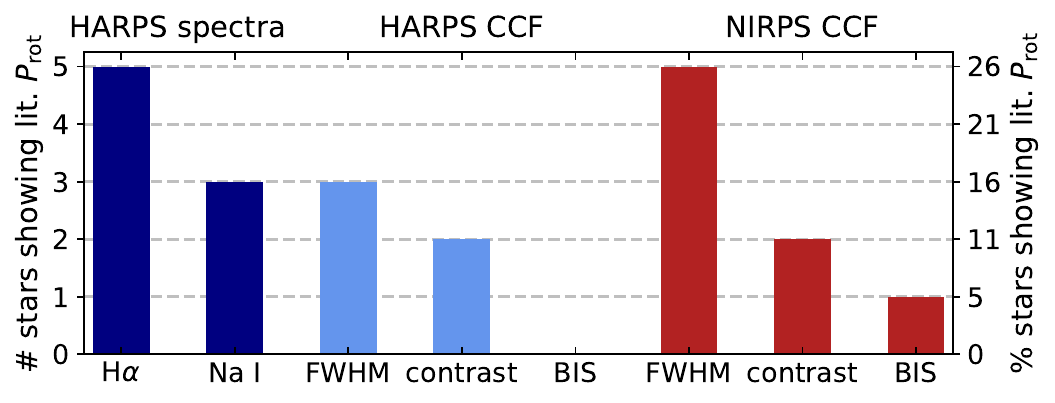}
    \caption{Number of stars for which H$\alpha$, \ion{Na}{i}, HARPS and NIRPS CCF parameters detect the stellar rotation period.}
    \label{fig:known_indices_prot_detection_hist}
\end{figure} 

We computed all spectral line-based activity indices using \texttt{ACTIN}\footnote{\texttt{v2.0\_beta14}, \url{ https://github.com/gomesdasilva/ACTIN2}} \citep{GomesdaSilva2018, GomesdaSilva2021} and the order-by-order spectra (to avoid merging artifacts). \texttt{ACTIN} computes indices by dividing the average flux in the activity sensitive lines by the average flux in reference regions, 
\begin{equation} 
    I = \frac{\sum^N_{i=i} F_i}{\sum^M_{j=1} R_j}, 
\end{equation} 
where $F_i$ is the flux in the line $i$ (mainly defined by the bandpass width used), $R_j$ the flux in the reference region $j$, $N$ the number of lines used ($N$ = 2 for \ion{Na}{i}, $N$ = 1 for the rest), and $M$ the number of reference regions. \texttt{ACTIN}'s input parameters to compute the H$\alpha$06, H$\alpha$16 and \ion{Na}{i} indices are described in \texttt{ACTIN} documentation, while the parameters for the NIR indices will be described in Sect. \ref{section:section_4}.

For each time series (CCF or line-based index), we applied a sequential 3$\sigma$-clipping from the median for each parameter and respective errors to remove outliers due to poor telluric correction, weather and instrumental issues, or stellar flares.

To measure the strength and direction of the relationships between pairs of activity indices, we computed Spearman rank-order correlation coefficients \citep{Kendall1979,Kokoska2000}, using the \texttt{SciPy} (v1.15.3) Python package \citep{Scipy2020}. To account for measurement uncertainties, we used a bootstrap approach: assuming each point follows a Gaussian distribution with standard deviation equal to its uncertainty, we resampled the data and recomputed $\rho_S$ and its $p$-value $10^4$ times. Correlations are considered significant when the median $p$-value is $\leq 0.5\%$ and the $\rho_S$ 95\% confidence interval excludes 0, and strong when $|\text{med }\rho_S| \geq 0.4$.
We note that Spearman correlation is more reliable at phase shifts of 0 and $\pi$ and at intermediate phase shifts it can significantly underestimate or mask the true degree of dependence \citep[e.g.,][]{2019MNRAS.487.1082C, 2025A&A...703A.245S}.

To partially mitigate this limitation and search for rotational modulations compatible with stellar rotation periods, we complement the correlation analysis with Generalized Lomb-Scargle (GLS) periodograms for each CCF parameter and line-based activity indicator \citep{Zechmeister2009, VanderPlas2018}, using the implementation available in the \texttt{astropy} (v6.1.7) package \citep{Astropy2022}. Together, these two approaches provide a more complete picture of the relationships between activity indices than either method alone.
To assess the significance of a signal, we examined the height of the pea\ion{K}{i}n the power spectrum and compared it to background peaks that may arise from noise using the False-Alarm Probability (FAP), computed analytically following \cite{Baluev2008}.
For each GLS periodogram, we defined a grid of periods going from 1.5 days, to exclude daily aliases, to the time span of the time-series. 
We do not report uncertainties on the detected $P_\text{rot}$, as how to estimate them is debated \citep[see][]{VanderPlas2018}.
As an auxiliary diagnostic, we computed the window function (WF) periodogram, following \citep{VanderPlas2018}, which gives information about periodicities arising from the cadence of the observations, and inspected it alongside each GLS periodogram to check for coincident peaks (none were found for any of the detected $P_\text{rot}$ signals).

To assess if we are able to detect the stellar $P_\text{rot}$, we devised search windows, listed in Table \ref{tab:stellar_params}, based on the literature $P_\text{rot}$ for each star (Table~\ref{tab:prot_lit}) and periodicities found in the reference indicators.
The windows were built to encompass the range of available literature values for each star.
For Gl 707 and GJ 3737, the literature values differ substantially (Table~\ref{tab:prot_lit}), so we adopted disjoint windows, one around each value.
These are the only stars for which a window encompasses the second harmonic ($P_\text{rot}/2$) of one of the literature values.
While testing new lines, a detection of $P_\text{rot}$ is considered significant if it has FAP $< 0.1$\% and is within the search window.

\subsection{Choice of reference activity indicators}

H$\alpha$, \ion{Na}{i}, and the CCF parameters for both instruments together provide many potential reference activity indicators and using all of them would make our analysis very complex. 
Since we are primarily interested in rotationally modulated activity signals, we evaluate each indicator by its ability to detect $P_\text{rot}$. Long-term signals such as magnetic cycles \citep[with durations of at least 3\,yr,][]{2025A&A...696A.230I}, while potentially present, fall outside our observing baseline (less than 2\,yr) and the scope of this work.
We computed their GLS periodograms and checked if the search windows listed in Table \ref{tab:stellar_params} contained any peak with FAP < 0.1\%. 
For H$\alpha$, we used a central bandpass of 0.6\,{\AA}, following indications from \cite{GomesdaSilva2022,GomesdaSilva2025} and as discussed in Appendix \ref{subappendix:halpha}.
The measurement of the HARPS CCF parameters has significant noise, largely due to the low S/N values of the spectra. 
Figure \ref{fig:known_indices_prot_detection_hist} shows the number of period detections for each potential reference indicator. 
Although the FWHM of the HARPS CCF matches \ion{Na}{i} in detection count, we excluded it due to this elevated noise, which makes individual measurements less reliable.
We ultimately chose to benchmark the new NIR activity indices against H$\alpha$, \ion{Na}{i}, and the FWHM of the NIRPS CCF. 

\section{Correlations and rotational modulation of NIR indices}
\label{section:section_4}

\subsection{Activity indices parameters}
\label{subsection:indices_params}

To compute activity indices from the spectra, we need to define two types of spectral regions: a central bandpass centered on the line of interest, where the flux is integrated, and reference regions sampling the local continuum on either side. The index is then computed as the ratio of the flux in the central bandpass to that in the reference regions, normalizing out the overall flux level. Retaining reference regions reduces sensitivity to imperfect continuum normalization, even when the spectra have been continuum-normalized, and we therefore define them for all indices. The pseudo-continuum is not necessarily flat, particularly in M dwarfs, where in certain regions there is a molecular veil that reduces the continuum.
The spectral lines compiled here have been studied in the literature using a variety of methods and parameters to extract activity indicators \citep{Schofer2019,Fuhrmeister2020,Fuhrmeister2022,Fuhrmeister2023,Cortes-Zuleta2023,GomesdaSilva2025}.
As the correlation between a line flux and activity is highly dependent on the central bandpass used \citep{GomesdaSilva2022}, we chose to define our own reference bands and central bandpass.

We computed the FWHM of each line from the master 1D spectra using the \texttt{ARES} code \citep{Sousa2007,Sousa2015}, as described in Appendix \ref{appendix:appendix_c}, and used the median of the FWHM of all sample stars as a first guess of the central bandpass. 
Then, we tried different configurations of position and width of two reference bands on the bluer and the redder sides of the line, similarly to \cite{GomesdaSilva2011,GomesdaSilva2012,GomesdaSilva2022}.
The reference bands were manually chosen to avoid telluric corrections residuals or other deep spectral lines, to minimize biases. 
To understand if our chosen configuration was influencing the calculated index (e.g. by containing tellurics), we computed the nominal (non-bootstrap) $\rho_S$ between the index and the ratio of the fluxes in the reference bands ($R_1$/$R_2$). 
Ideally, the correlation should not exist, otherwise it could mean that the ratio of the flux of the reference regions is not constant in time, introducing spurious variability in the index values that is unrelated to activity. 
The chosen configuration of reference bands was the one that minimized this correlation for all stars, with $p$-value $> 0.1$\% or, if $p$-value $\leq 0.1$\%, $|\rho_S| < 0.4$, as listed in Table \ref{tab:actin_params_final}. 

\begin{figure*}[t!]
    \centering
    \includegraphics[width=\linewidth]{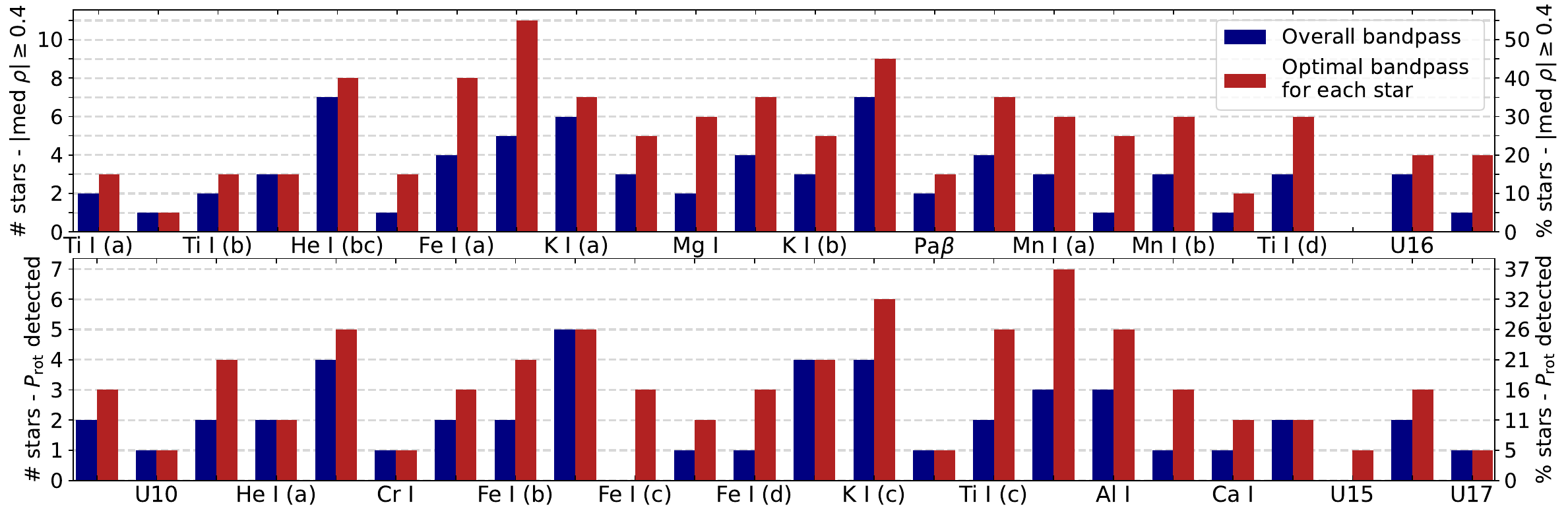}
    \caption{Top: comparison of number and percentage of stars where each NIR index showed a strong (and significant) correlation with any of the reference indicators, using either the overall compromise bandpass or the bandpass optimal for each star. 
    Bottom: same for stars where we could detect the rotation period with each NIR index.}
    \label{fig:correlations_periods_bp_comparison}
\end{figure*}

Defining the central bandpass for each NIR index presented a challenging task. 
The central bandpass adopted in previous studies is not necessarily the optimal choice for all stars because the line profiles change with stellar parameters (such as temperature, rotation, and metallicity), resulting in different line widths or depths for different stars, which are changes that are not related to their activity levels.  
In some cases, a narrow bandpass is chosen to minimize contamination by airglow \citep{Schofer2019,Fuhrmeister2023} or because a broader one would only add noise for fainter stars with lower S/N spectra. In other cases, a bandpass encompassing the full line is preferred \citep{GomesdaSilva2011,Robertson2016}.
These choices can interfere with the sensitivity of the indicator to activity, as is the case for H$\alpha$ where the line core measures variability in the chromosphere (mostly plages), while the line wings are sensitive to layers closer to the photosphere (mostly spots), and the combination of these two signals can balance each other and degrade the correlation with an activity indicator that follows just one of the layers \citep[Branco et al. in prep]{GomesdaSilva2022,2022A&A...664A..34A,2024A&A...683A.106A}.
In any case, one choice is common to most studies -- adopting the same central bandpass for different stars. 
That said, the best central bandpass depends on the chosen metric: whether the index correlates with reference indicators or if it can detect the stellar $P_\text{rot}$. This is also not necessarily the same for each metric or star, as different line regions probe different processes and atmospheric depths.
For each NIR index, we defined a grid of central bandpasses with a minimum width of 0.1\,{\AA}, a grid step of 0.1\,{\AA}, and a maximum width that encompassed the entirety of the line in most stars. Given the resolution of NIRPS spectra, 0.1\,{\AA} captures the flux of at most three resolution elements.
We computed sigma-clipped time-series for each version of the activity index, obtaining the corresponding Spearman correlations with H$\alpha$, \ion{Na}{i}, and the NIRPS CCF FWHM, and the GLS periodograms of those time-series. 
To choose the final central bandpass, we used a scoring system in which each bandpass accumulates votes across all stars and both metrics. For each star, a bandpass receives a vote if it belongs to at least one of two sets:
\begin{itemize}
    \item Correlations set: bandpasses that obtained a significant and strong ($|\text{med } \rho_S| \geq 0.4$) with at least one reference indicator;
    \item Periods set: bandpasses that detected the stellar $P_\text{rot}$.
\end{itemize} 
For each set, we counted the number of stars for which each bandpass fulfilled the corresponding criterion. The chosen bandpass is the one with the highest average count across both sets. When a tie occurs, the count in the periods set is used as a tiebreaker, as periodic modulations are in principle a more direct indicator of activity than a correlation alone. For clarity, we refer to this selected bandpass as the overall bandpass, applied uniformly to all stars.

\begin{figure}[t!]
    \centering
    \includegraphics[width=\linewidth]{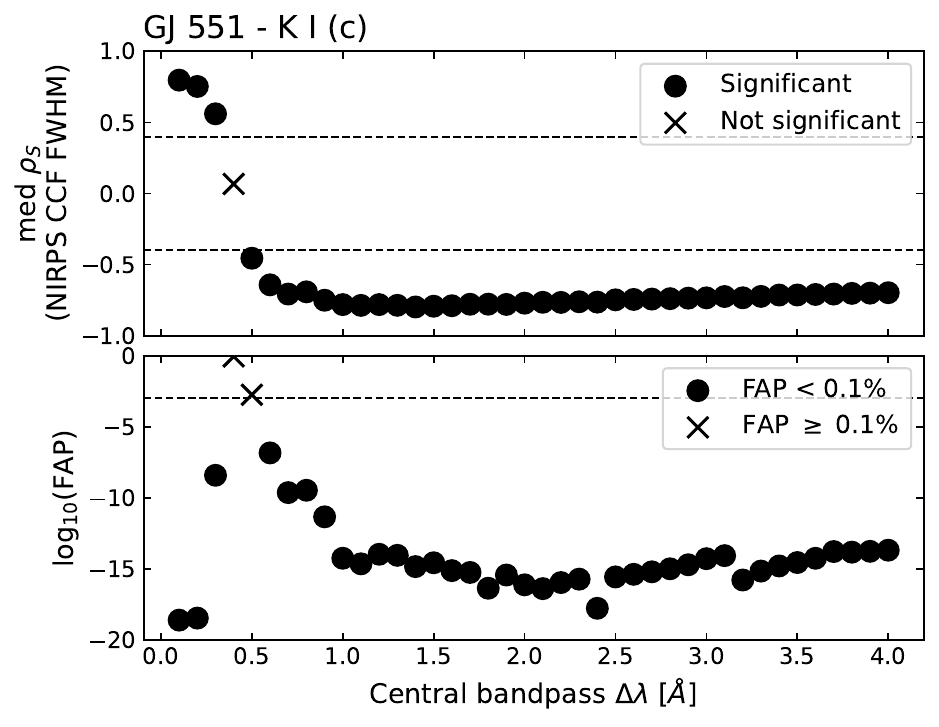}
    \caption{Correlation with NIRPS CCF FWHM and $P_\text{rot}$ detection using \ion{K}{i} (c) in Gl 551 observations, as a function of the central bandpass used to compute the activity index.
Upper panel: median Spearman correlation coefficient between the \ion{K}{i} (c) index and NIRPS CCF FWHM. Horizontal dashed lines mark the thresholds ($\pm$0.4) for strong or weak correlations.
Lower panel: lowest logarithmic FAP in Gl 551's $P_\text{rot}$ search window (70--115 days). Horizontal dashed line marks the 0.1\% threshold.}
    \label{fig:bandpass_GJ551_KIc}
\end{figure}

\begin{figure}[t!]
     \centering
     \includegraphics[width=\linewidth]{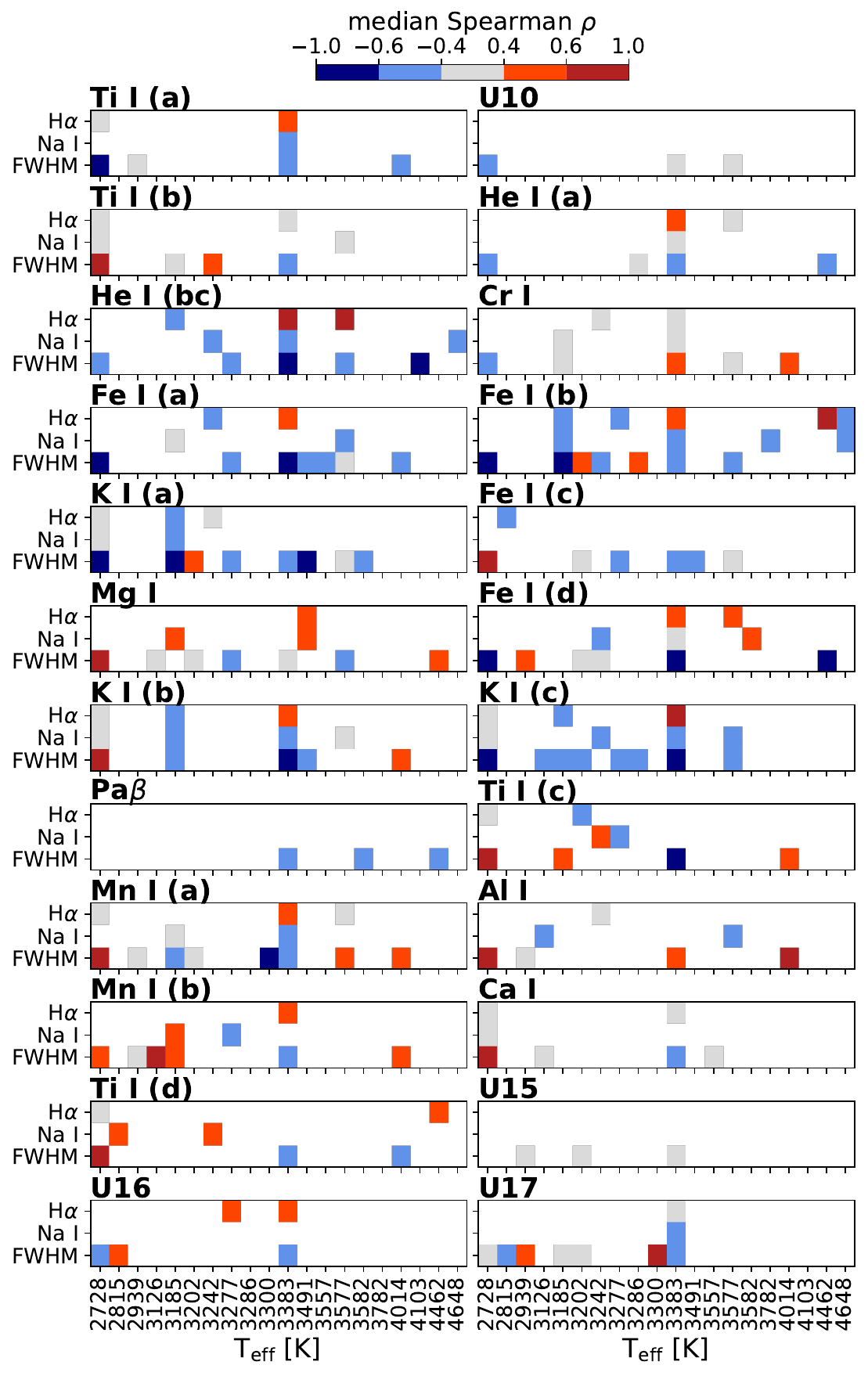}
     \caption{Correlations between each NIR index and the reference activity indicators, as a function of $T_\text{eff}$. The blank squares indicate non-significant correlations (med $p$-val $>$ 0.5\%, 95\% $\rho$ CI $\ni 0$), while the colored squares indicate significant correlations.}
    \label{fig:correlations_nir_teff}
\end{figure}

\begin{figure}[t!]
     \centering
     \includegraphics[width=\linewidth]{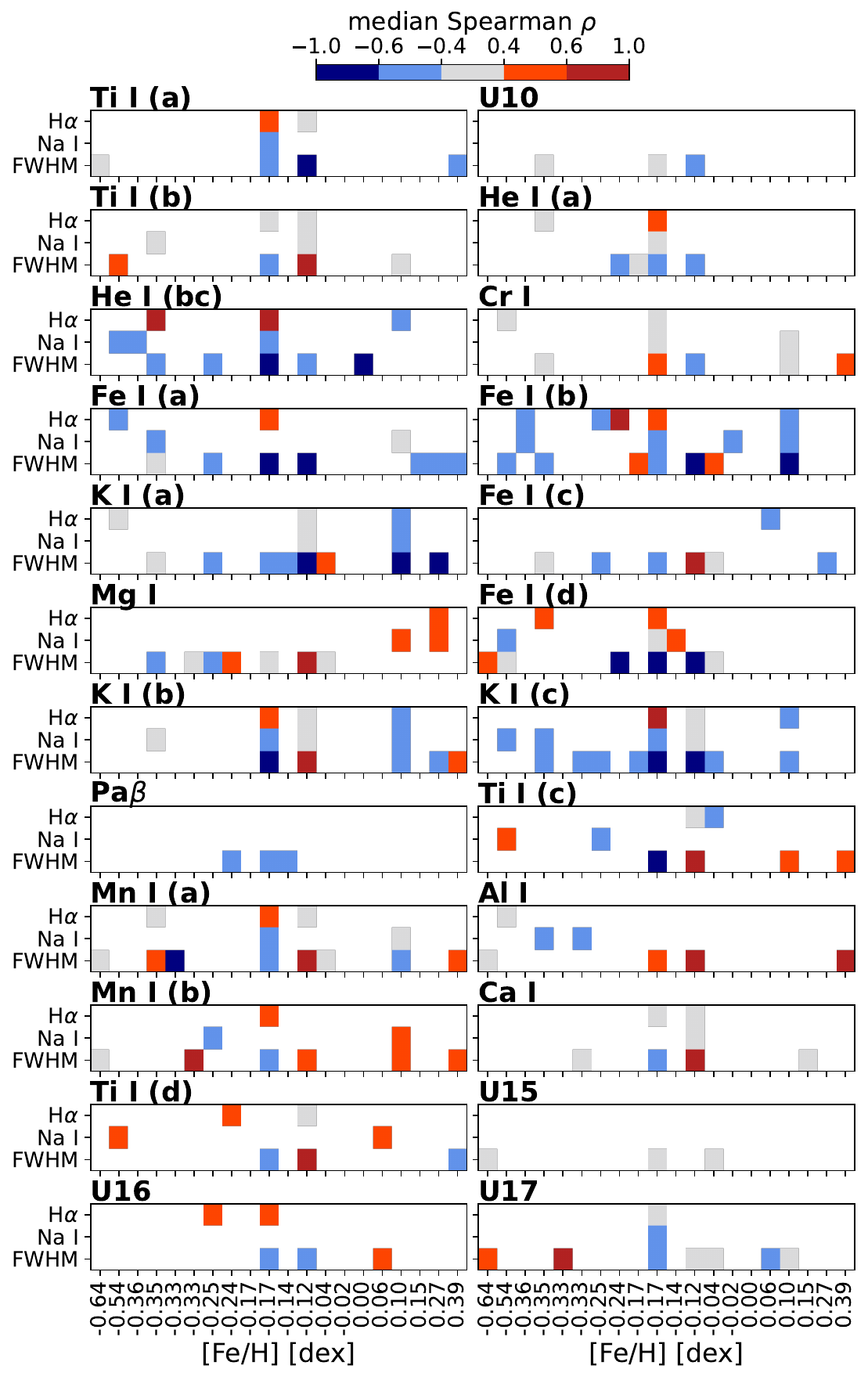}
     \caption{Same as Fig.~\ref{fig:correlations_nir_teff}, but as a function of [Fe/H].}
     \label{fig:correlations_nir_feh}
\end{figure}

What if instead of using this ``overall'' bandpass, we tailored it to each index-star combination? We defined two ``optimal'' central bandpasses for each star: one optimized for correlations with reference indicators and the other for $P_\text{rot}$ retrieval:
\begin{itemize}
    \item Optimal for correlations: selects the bandpass where the index has the strongest significant correlation (med $p$-val $\leq$ 0.5\%, 95\% $\rho$ CI $\not\ni 0$) with any of the reference indicators. If none exists, it falls back to the overall bandpass.
    \item Optimal for $P_\text{rot}$: selects the bandpass where the index is able to recover the $P_\text{rot}$ with the lowest FAP. If none meets this threshold, the latter is increased to 1\% FAP. If even that fails, it falls back to the overall bandpass.
\end{itemize}
Table \ref{tab:actin_params_final} shows the final input parameters for \texttt{ACTIN}, the maximum central bandpass tested, and the overall one. Tables \ref{tab:correlation_bp} and \ref{tab:period_bp} list the optimal bandpasses for each NIR index and each star.  

\begin{figure}[t!]
    \centering
    \includegraphics[width=\linewidth]{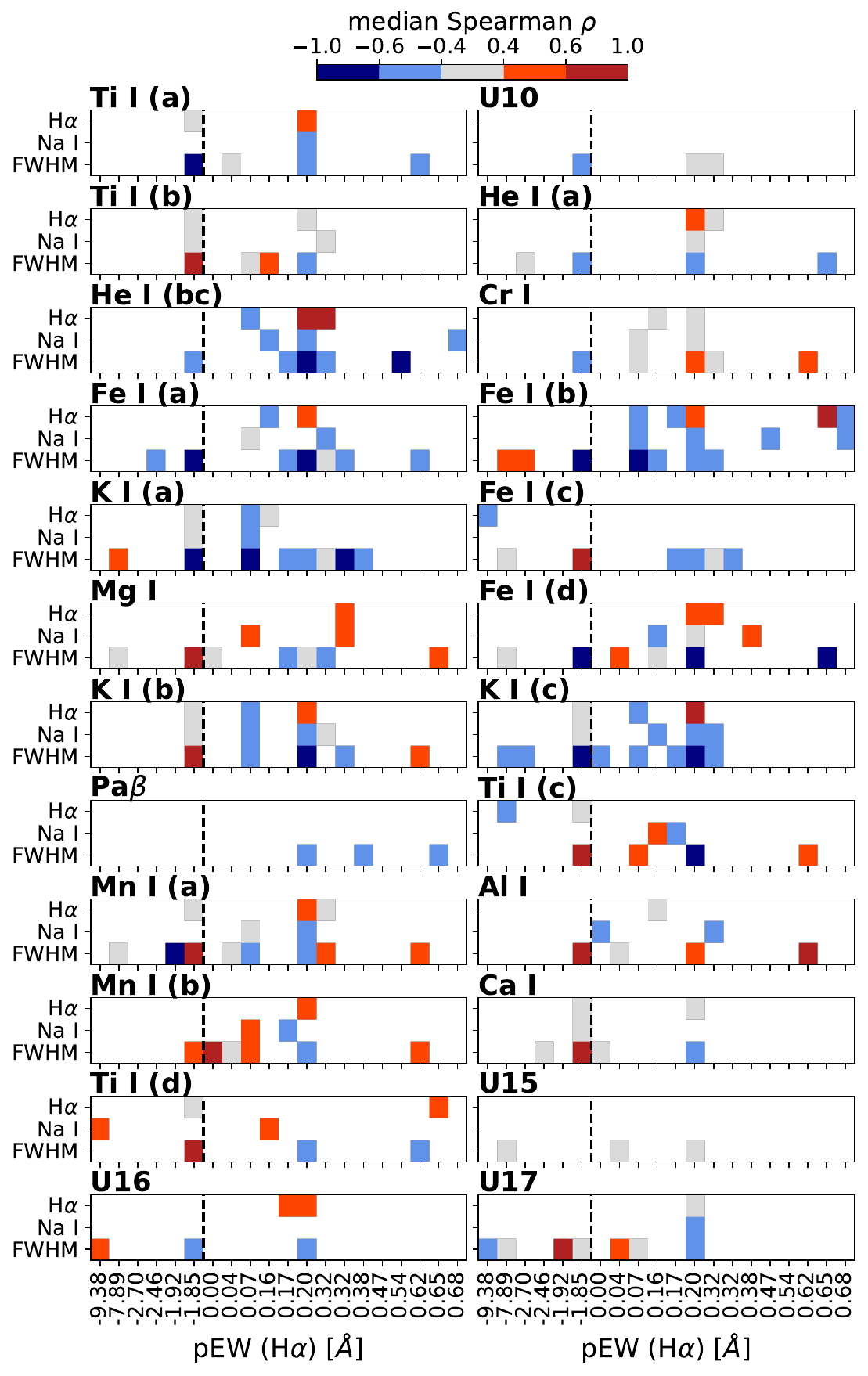}
    \caption{Same as Fig.~\ref{fig:correlations_nir_teff}, but as a function of pEW(H$\alpha$). The dashed vertical line is the boundary ($-$0.6) between H$\alpha$ active and non-active stars.}
    \label{fig:correlations_nir_pEW_Ha}
\end{figure}

\subsection{Central bandpass performance comparison}

To compare the differences in correlations and $P_\text{rot}$ detections between using the overall or star-optimal bandpasses, we counted, for each NIR index, the stars showing $|\text{med }\rho_S|\geq0.4$ with any reference indicator and those where $P_\text{rot}$ was deemed detected. These counts are shown in Fig.~\ref{fig:correlations_periods_bp_comparison}. Using the star-optimal bandpasses, \ion{Fe}{i} (b) has a strong correlation with reference indicators in 55\% of the sample, followed by \ion{K}{i} (c) with 45\%. Regarding $P_\text{rot}$, \ion{Mn}{i} (a) found it for 7 stars (37\%) and \ion{K}{i} (c) for 6 (32\%), a substantial upgrade over the overall bandpasses.

The optimal bandpass for correlations is not necessarily the same as that for $P_\text{rot}$ detection, which may cause the overall bandpass to favor one of the metrics. 
Therefore, it is important to note that most previous studies use a single bandpass to perform the entirety of their analysis, which simplifies the computation of the indices and the interpretation of the results, at the expense of potentially identifying signals that are specific for each index - star case. 
Spectral lines behave differently for a variety of reasons (different activity level and phenomena, temperature, metallicity, rotational broadening, etc.), so including the flux of different parts of a line allows us to probe different heights of the stellar atmosphere or change the index sensitivity to different activity phenomena. 
This way, using the star-optimal central bandpass allows us to probe this parameter space for signals related to activity, at the cost of increasing the number of trials and therefore the expected number of false positives. Nevertheless, in the remainder of this work we will use the star-optimal central bandpasses, listed in tables \ref{tab:correlation_bp} and \ref{tab:period_bp}.

Another concern is the possibility of fine-tuning the activity index to noise, rather than genuinely probing a part of the line that is more sensitive to activity. In the presence of noise, slightly changing the bandpass produces a slightly different value, which could artificially improve a correlation or periodogram peak. However, when analyzing the behavior of the correlations and periodograms as a function of the central bandpass, we found that for some indices and stars the variations are large and structured rather than subtle and noisy, suggesting that the bandpass is genuinely probing different parts of the line rather than fine-tuning noise. Gl 551 provides a clear example of this, as seen for \ion{K}{i} (c) in Fig.~\ref{fig:bandpass_GJ551_KIc}, though not all stars show equally strong modulation. The inversion of correlation with increasing central bandpass and the degradation of the FAP in the $P_\text{rot}$ search window showcases the need to carefully choose the central bandpass used for activity index computation. Studying the astrophysical nature of this behavior was out of this work's scope, but our results suggest that the central bandpass can be tuned to enhance an index's sensitivity to activity in M dwarfs.

\begin{figure*}[t!]
    \centering
    \includegraphics[width=\linewidth]{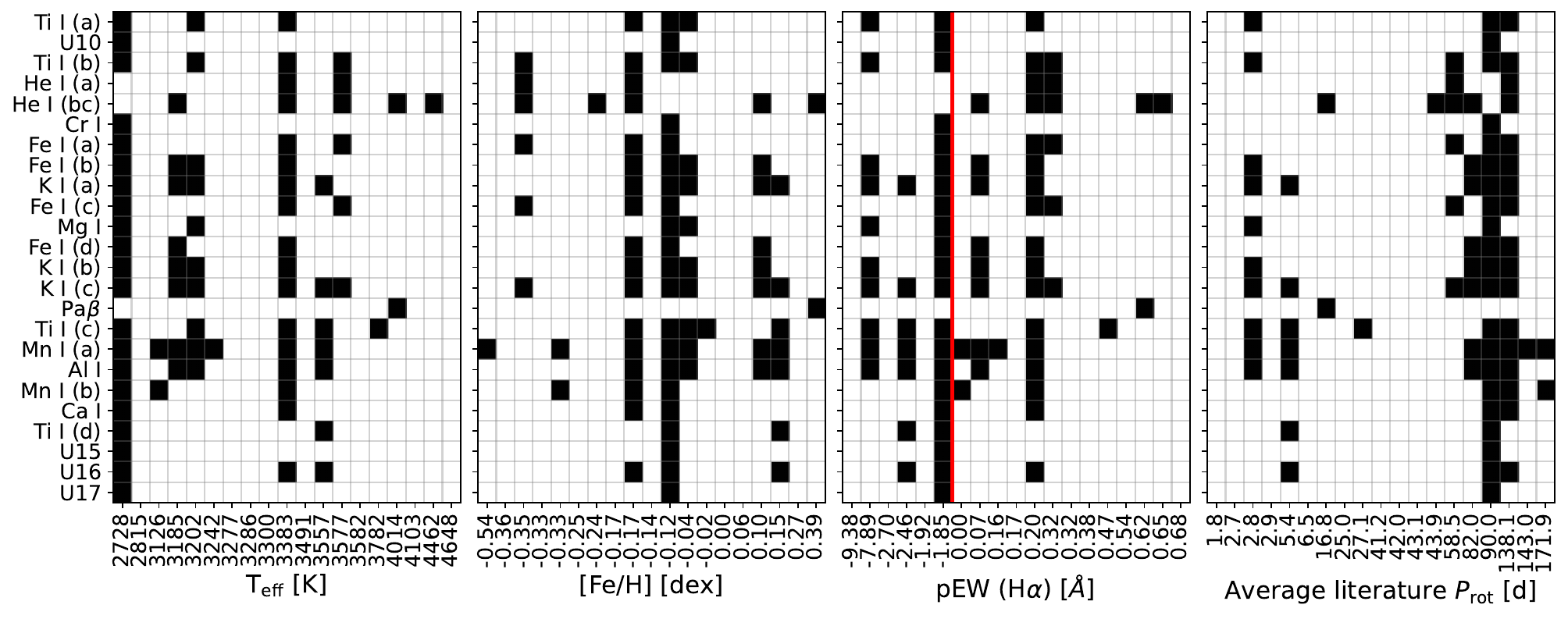}
    \caption{Rotation period detections with each NIR index, as a function of $T_\text{eff}$, [Fe/H], pEW(H$\alpha$) and average $P_\text{rot}$ reported in the literature. Black squares indicate detection, while blank squares indicate no detection. Vertical red line in the pEW(H$\alpha$) subplot indicates the threshold between H$\alpha$ active and inactive stars.}
    \label{fig:prot_detection_star_params_map}
\end{figure*}

\begin{figure}[h]
    \centering
    \includegraphics[width=\linewidth]{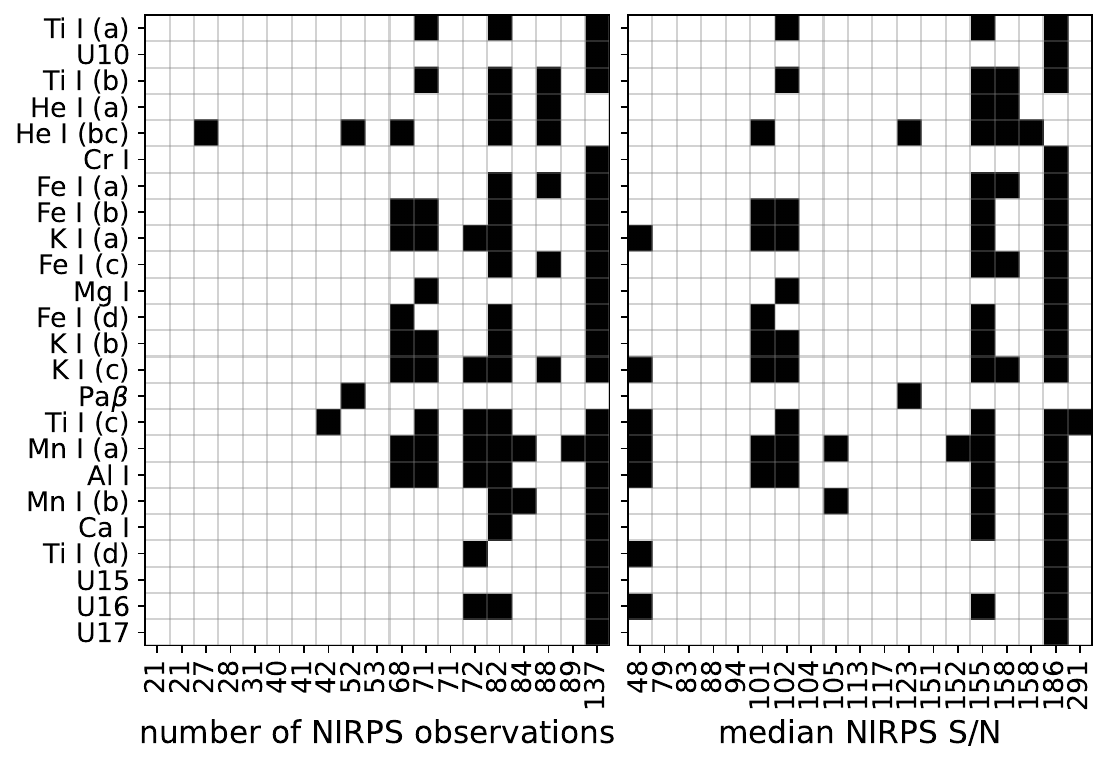}
    \caption{Same as Fig. \ref{fig:prot_detection_star_params_map}, but as a function of number of observations and median S/N of individual spectra across all orders.}
    \label{fig:prot_detection_obs_params_map}
\end{figure}

\subsection{Correlations with known activity indices} 

Figures \ref{fig:correlations_nir_teff}, \ref{fig:correlations_nir_feh} and \ref{fig:correlations_nir_pEW_Ha} show the distribution of Spearman correlations between the NIR activity indices and the reference indicators as a function of the stellar parameters $T_\text{eff}$, [Fe/H] and pEW(H$\alpha$), respectively.
We note that most strong correlations have $0.4<|\text{med }\rho_S|<0.6$ and tend to be with NIRPS CCF FWHM rather than with H$\alpha$ and \ion{Na}{i}, which can be caused by the lower S/N in the HARPS spectra. 
Only 8 of the indices display more correlations than anti-correlations, with 3 indices having a tie and the remaining 13 indices having more anti-correlations.
Gl 551 and Gl 581 show strong correlations in the majority of the NIR indices, which is expected since most of the NIR lines compiled were extracted from \cite{GomesdaSilva2025} (recall Table \ref{tab:activity_indicators}), which studied those two stars.

Regarding effective temperature, the very few correlations in several of the indices do not allow us to extract meaningful insights. 
Nevertheless, \ion{K}{i} (c) clearly tends to correlate more for cooler stars (8 of the 9 stars showing strong correlations occur for $T_\text{eff} \leq 3383$ K). 
The same is seen to a lower degree in \ion{Ti}{i} (c), \ion{Fe}{i} (b), \ion{Mn}{i} (a) and \ion{Mn}{i} (b).
As for metallicity, the \ion{He}{i} (bc), \ion{Fe}{i} (b), \ion{K}{i} (c), \ion{Mn}{i} (a) and \ion{Mn}{i} (b) indices tend to correlate more for (relatively) lower metallicities. In the rest of the cases, the correlations are too spread out to draw further insights.
Regarding pEW(H$\alpha$), even though H$\alpha$ active stars constitute a small portion of our sample (6 out of 20 stars), we observe that the bulk of the correlations are in inactive stars, with Pa$\beta$ correlating only in those. Among the active stars, Gl 551 (pEW(H$\alpha$) = $-$1.862\,{\AA}) consistently shows correlations.

\subsection{Stellar rotation period detections}
\label{section:prot_nir}

Figures \ref{fig:prot_detection_star_params_map} and \ref{fig:prot_detection_obs_params_map} show $P_\text{rot}$ detection maps as a function of stellar parameters ($T_\text{eff}$, [Fe/H], pEW(H$\alpha$) and average literature $P_\text{rot}$) and observational parameters (number of observations and median S/N). GJ 3618 was not included in the $P_\text{rot}$ analysis due to the absence of a literature $P_\text{rot}$.
$P_\text{rot}$ was found for eleven stars (58\%), with \ion{Mn}{i} (a) leading with seven detections, followed by \ion{K}{i} (c), \ion{He}{i} (bc), \ion{K}{i} (a) and \ion{Al}{i}. Three stars stand out: Gl 285, Gl 551, and Gl 581. The high detection count in the latter two is expected, as many lines in our list were drawn from \cite{GomesdaSilva2025}, where they were selected for detecting $P_\text{rot}$ in these stars.

Overall, we observe a weak tendency of detections towards cooler stars, mainly carried by Gl 551 and Gl 285. \ion{Ti}{i} (a), \ion{Fe}{i} (b), \ion{K}{i} (a), \ion{K}{i} (b), \ion{K}{i} (c), \ion{Mn}{i} (a), \ion{Al}{i}, \ion{Mn}{i} (b), and \ion{Ca}{i} prefer lower $T_\text{eff}$, while \ion{He}{i} (a) only detects $P_\text{rot}$ for relatively high $T_\text{eff}$. We do not observe any clear tendencies with [Fe/H], although \ion{Fe}{i} (a), \ion{Fe}{i} (c), \ion{Mn}{i} (b) and \ion{Ca}{i} seem to prefer lower [Fe/H]. Concerning H$\alpha$ activity, \ion{He}{i} (a) and \ion{He}{i} (bc) only show detections for inactive stars, with the opposite happening for \ion{Ti}{i} (d). Finally, we observe a cluster of detections for stars with longer $P_\text{rot}$ values from the literature, with another smaller one around short periods. \ion{He}{i} (a), \ion{Fe}{i} (a), \ion{Fe}{i} (c), \ion{Fe}{i} (d), \ion{Mn}{i} (b), and \ion{Ca}{i} only detect long $P_\text{rot}$. 
We note that U10, \ion{Cr}{i}, Pa$\beta$, U15, and U17 detected $P_\text{rot}$ for only one star each -- Gl 707 in the case of Pa$\beta$ and Gl 551 for the rest, two stars with different stellar properties. For this reason, no meaningful trend can be inferred.
We also note that both Gl 551 and Gl 581 are slow rotators, which influences this result and contributes to the clustering at longer $P_\text{rot}$ values. When detecting a rotation period, a crucial factor is, as expected, the number of observations -- most detections were for stars observed at least 50 times -- as well as their S/N. Additionally, there may be some observational bias specific to this sample: stars with longer $P_\text{rot}$ tend to have more observations, possibly because slower rotators are typically less active and so favored as candidates for long-term planet searches. The cadence of our observations (spread out over months to years, with gaps that can be comparable to or exceed the shortest $P_\text{rot}$ we have) may also hinder dense phase curve sampling for rapid rotators, potentially increasing the risk of aliasing and reducing sensitivity to short-period signals.

\begin{figure}[t!]
    \centering
    \includegraphics[width=\linewidth]{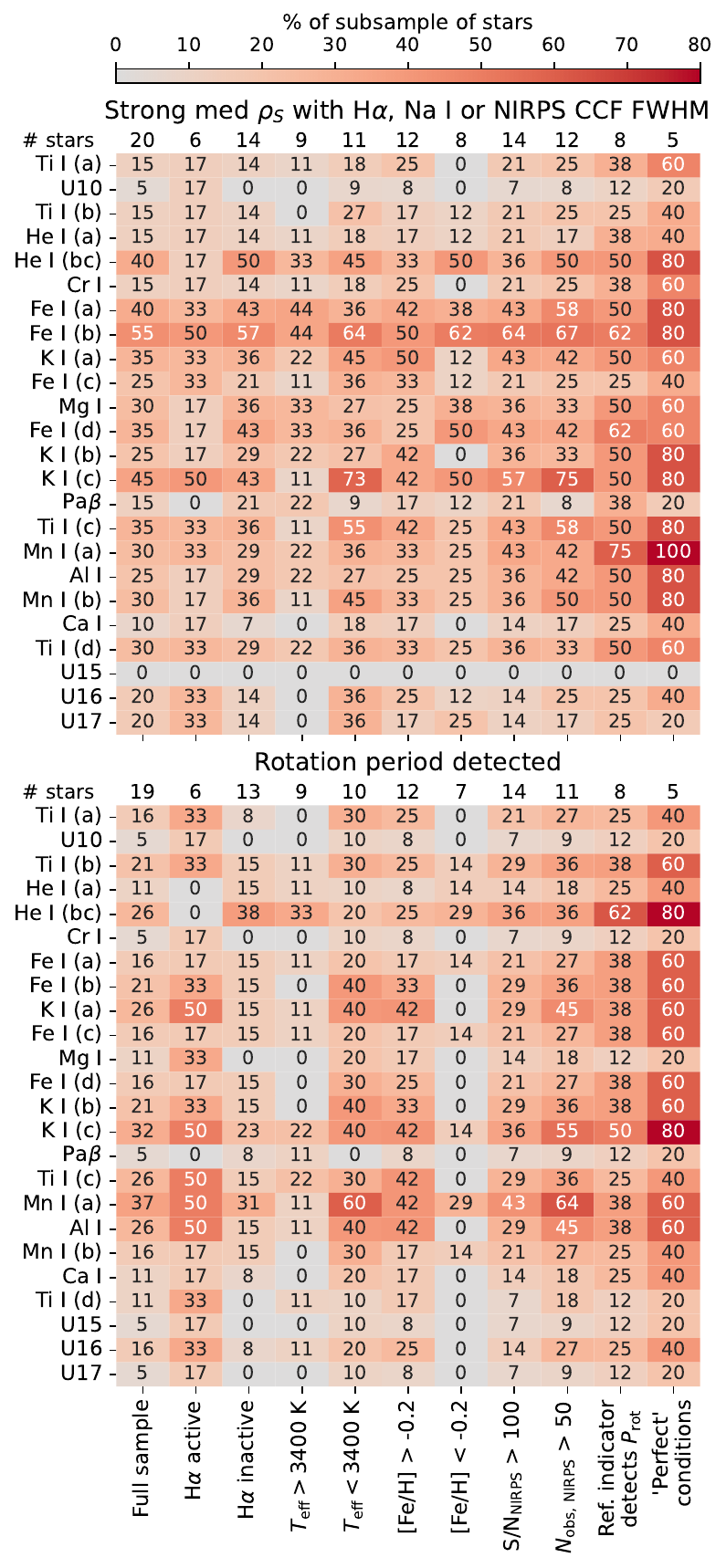}
    \caption{Percentage of stars showing strong correlations with (any) reference indicators or $P_\text{rot}$ detections with each NIR index for all subsamples tested, accompanied by the number of stars in each subsample.}
    \label{fig:subgroup_heatmaps}
\end{figure}

\subsection{Joint analysis of stellar subsamples}

We divided the sample according to ten criteria, both stellar and observational. These included: 
\begin{itemize}
    \item H$\alpha$ active or inactive stars;
    \item $T_\text{eff}$ above or below 3400 K;
    \item $[$Fe/H$]$ above or below $-$0.2 dex;
    \item median NIRPS spectra S/N across all orders over 100;
    \item number of NIRPS observations over 50;
    \item whether we could detect $P_\text{rot}$ with the reference indicators;
    \item simultaneously fulfilling the last three conditions, deemed as observationally “perfect” conditions (Gl 1, Gl 551, Gl 581, Gl 682, and Gl 707).
\end{itemize}
For each subsample, we computed the fraction of stars showing strong correlations or $P_\text{rot}$ detection, as shown in Fig. \ref{fig:subgroup_heatmaps}. 
Comparing the percentage of strong correlations found in each subsample with the full sample, most (20/24) NIR indices perform better for cooler stars ($T_\text{eff} < 3400$ K), especially \ion{K}{i} (c). 
The same happens for stars with good observational aspects, namely $N_\text{obs, NIRPS} > 50$, where Pa$\beta$ was the only index performing worse. 
All indices, with the exception of U15 and U17, performed better when considering only ``perfect'' conditions, with \ion{Mn}{i} (a) leading with 100\%, followed by other eight indices reaching 80\% (4 out of 5).

Four factors highly increase our $P_\text{rot}$ detection rates: H$\alpha$ active stars, cooler stars, high $N_\text{obs, NIRPS}$, and detecting $P_\text{rot}$ in the reference indicators. These factors impact each other to some degree, as cooler stars have higher activity rates \citep{Henry2024} and higher activity rates often makes the detection of periods easier because of the increased amplitude of the indicator’s time series. 
The only NIR indices that performed better for H$\alpha$ inactive stars were \ion{He}{i} (a) and \ion{He}{i} (bc), with the latter being the only one that performed better for hotter stars (see the note on Pa$\beta$ in Sect.~\ref{section:prot_nir}).
The ability to detect the $P_\text{rot}$ with the reference indicators is clearly related to detecting it with the NIR indices. 
Additionally, looking at the ``perfect" subsample, \ion{He}{i} (bc) and \ion{K}{i} (c) are particularly good performers (80\%, 4 out of 5).

\subsection{Comparison with the literature}

Our approach is similar to \cite{GomesdaSilva2025}, combining analysis of correlations with reference indicators and searching for the rotation period in time series of indices. 
However, we differ from it and other previous approaches, because, when computing our activity indices, we first refined the central bandpass for each star, making correlations and rotation periods easier to detect. 
Moreover, we used the FWHM of the NIRPS CCF (derived from the full spectrum, rather than an individual spectral feature) as a reference indicator, which was not done by previous studies \citep{Schofer2019,Fuhrmeister2019,Fuhrmeister2020,Fuhrmeister2022,Fuhrmeister2023}. 
When comparing with literature, we will use results with the ``perfect'' conditions subsample, shown in Fig. \ref{fig:subgroup_heatmaps}.

\cite{Schofer2019}, \cite{Fuhrmeister2020} and \cite{Cortes-Zuleta2023} did not find the \ion{He}{i} NIR triplet very sensitive to activity. 
Our results agree for \ion{He}{i} (a), with which we found correlations or the $P_\text{rot}$ in 40\% (2 out of 5) of the sample, but disagree for \ion{He}{i} (bc), with which we found correlations in 80\% (4 out of 5) of the sample and the $P_\text{rot}$ in 80\%.
Regarding Pa$\beta$, our results agree with \cite{Schofer2019}, as we only found correlations or the $P_\text{rot}$ in 20\% (1 out of 5) of the sample. 
Contrary to \cite{Fuhrmeister2023}, we found no correlations with H$\alpha$, possibly due to the low S/N of both HARPS spectra in the H$\alpha$ region and NIRPS spectra in the Pa$\beta$ region. 
Additionally, we only found the $P_\text{rot}$ of one star, Gl 707, an H$\alpha$ inactive star and the one with the highest [Fe/H].

In our work, \ion{K}{i} (b) was not the best overall performer, but we found correlations in 80\% of the stars (4 out of 5), including two correlations with H$\alpha$, agreeing with \cite{Fuhrmeister2022}. 
The $P_\text{rot}$ was found for 60\% (3 out of 5) of the stars, agreeing with \cite{Terrien2022} and \cite{GomesdaSilva2025}. 
\ion{K}{i} (c) was also studied by \cite{Fuhrmeister2022}, with similar conclusions to \ion{K}{i} (b), although \cite{GomesdaSilva2025} found rotation periods for Gl 551 and Gl 581 with this line.
\ion{K}{i} (c) is one of the best activity indicators from our line list -- we found both correlations and the rotation period in 80\% (4 out of 5) of our sample.
This suggests that this line can be used as an activity indicator, in contrast to \cite{Fuhrmeister2022}.

Contrary to \cite{GomesdaSilva2025}, we did not find Gl 581's $P_\text{rot}$ with U10, \ion{Cr}{i}, \ion{Ti}{i} (d), U15 and U17, despite using the same spectral lines. This is likely because the activity index is computed differently between the two works. 
We found Gl 551's $P_\text{rot}$ with all lines compiled from \cite{GomesdaSilva2025}. With \ion{Ti}{i} (b), \ion{Fe}{i} (b) and \ion{Al}{i}, also used in \cite{Cortes-Zuleta2023}, we found the rotation period for 3 stars (60\%).

\section{AMATERASU: a tool for measuring activity indices}
\label{section:section_5}

\begin{figure}[t!]
    \centering
    \includegraphics[width=\linewidth]{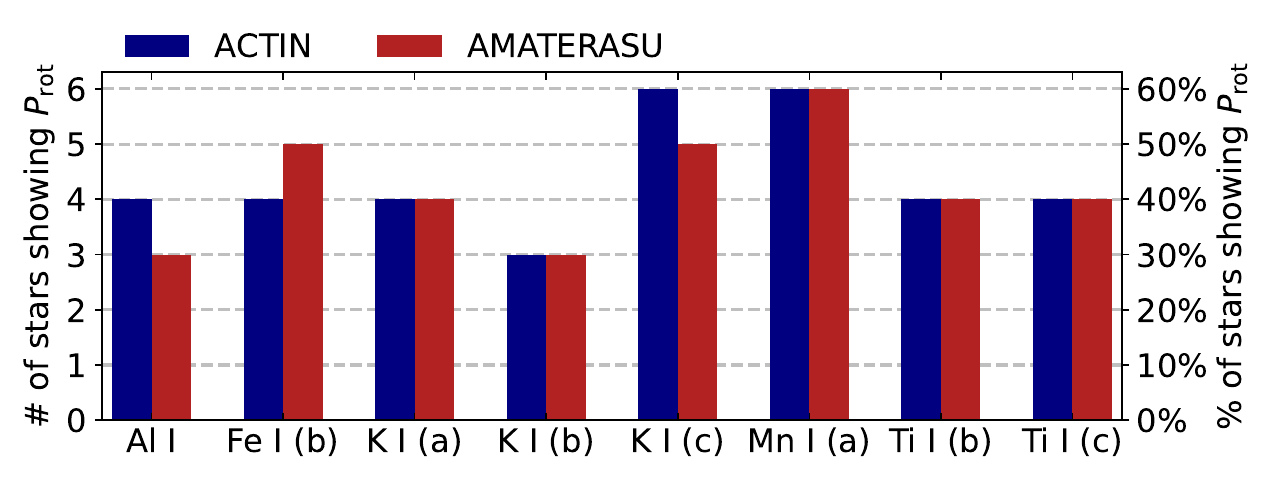}
    \caption{Number (and percentage) of stars showing $P_\text{rot}$ for each of the NIR lines tested when using \texttt{ACTIN} or {\tt AMATERASU}.}
    \label{fig:prot_detection_comparison_ACTIN_AMATERASU}
\end{figure}

Using appropriate parameters in the computation of the activity indices, namely the central bandpass, was shown above to be important to detect activity signals that could otherwise pass undetected. 
However, several tools that exist to compute spectral indices, like \texttt{ACTIN} \citep{GomesdaSilva2018,GomesdaSilva2021} and \texttt{iSTARMOD} \citep{2025ascl.soft12002L,2026AJ....171...15L}, often compute only one version of a given activity indicator using a fixed central bandpass, which may not be optimal to track stellar activity for different stars \citep{GomesdaSilva2022,GomesdaSilva2025}.

To address this, we built the AutoMATic Equivalent-width Retrieval for Activity Signal Unveiling code ({\tt AMATERASU}), a simple publicly-available Python tool\footnote{\url{https://github.com/telmonteiro/AMATERASU}} that automates the bandpass optimization procedure described above. 
Because identifying the optimal bandpass required extensive analysis with \texttt{ACTIN}, {\tt AMATERASU} is a by-product of this work, released to make the methodology available to the community.

{\tt AMATERASU} enables users to easily compute spectral pEWs, search for periodicities in their time-series and identify whether they match an input period -- for example, if the period observed in RV is of stellar origin. 
In practice, it tests if a given period can be obtained by adjusting different central bandpasses from a grid to a given target line, thereby determining whether the period is also manifested through line deformations (indicating stellar noise). 
This tool could decrease false-positives arising from misidentified periodicities in RVs and help improve planet search surveys.
\texttt{AMATERASU} implements the methodology outlined above (and detailed in Appendix~\ref{appendix:appendix_e}). While inspired by \texttt{ACTIN}, it computes indices differently and integrates additional features, such as data cleaning, GLS periodograms, and Spearman correlation analyses.
The automatic procedure in {\tt AMATERASU} works best for symmetrical absorption lines, but the user can manually tune the parameters to obtain an index based on whichever line profile they choose.

\subsection{Validation against ACTIN}

To verify that {\tt AMATERASU} automatically reproduces the results obtained with the manually optimized \texttt{ACTIN} bandpasses, we chose eight symmetrical absorption lines (Table \ref{tab:activity_indicators}) that had a consistent shape (e.g., not filled-in or heavily blended) and detected $P_\text{rot}$ of at least 4 stars with \texttt{ACTIN}: \ion{Al}{i}, \ion{Fe}{i} (b), \ion{K}{i} (a), \ion{K}{i} (b), \ion{K}{i} (c), \ion{Mn}{i} (a), \ion{Ti}{i} (b) and \ion{Ti}{i} (c). We used a sample of ten stars with at least 50 observations with NIRPS and a $P_\text{rot}$ well constrained in the literature: Gl 1, Gl 285, Gl 551, Gl 581, Gl 643, Gl 682, Barnard's star, Gl 707, GJ 3379 and Smethells 20.
To validate {\tt AMATERASU}'s parameters, our goal is to achieve a number of $P_\text{rot}$ detections comparable with using \texttt{ACTIN} with the optimal bandpasses (recall Sect. \ref{section:prot_nir}). We tested {\tt AMATERASU} with several different combinations of parameters (flux percentile for the continuum and multipliers for the central bandpass and continuum windows) and counted, for each index, the stars where $P_\text{rot}$ was detected (FAP < 0.1\% and inside the search window). 
As the central bandpass and continuum windows were defined automatically, the range of bandpasses is not necessarily the same as in the previous analysis with \texttt{ACTIN}.
We note that one of the shortcomings of {\tt AMATERASU} is the failure of automatic window definitions for lines that are in emission, blended, or exhibiting resolved Zeeman splitting, which is the case for \ion{K}{i} (a), \ion{K}{i} (b) and \ion{Al}{i} in Gl 285.
For this reason, these cases were excluded from both the \texttt{ACTIN} and {\tt AMATERASU} counts.
Figure \ref{fig:prot_detection_comparison_ACTIN_AMATERASU} illustrates the performance of both tools, using the following configuration of {\tt AMATERASU}: 75th percentile of the flux as the continuum, 5 times the line's FWHM for the maximum bandpass and 6 times that as the continuum window. 

With this configuration, the new tool recovered $P_\text{rot}$ in at least as many stars as \texttt{ACTIN} for most lines, except \ion{Al}{i} and \ion{K}{i} (c), and outperformed it in \ion{Fe}{i} (b). We stress that, as we are dealing with counts, the stars for each NIR index are not necessarily the same between the two tools.

\section{Conclusions}
\label{section:section_6}

Stellar activity remains a major limitation to exoplanet detection and precise characterization, particularly for late-type stars, prime targets of current and future surveys. As high-resolution NIR instruments become increasingly important, assessing reliable activity indicators in this wavelength regime is essential.

In this work, we evaluated the capability of several near-infrared spectral lines compiled from the literature to trace stellar activity using simultaneous HARPS and NIRPS observations of a sample of 20 K- and M-dwarf stars. 
Activity indices were computed with \texttt{ACTIN} for both optical and NIR lines, adopting the H$\alpha$ and \ion{Na}{i} D indices and the NIRPS CCF FWHM as reference indicators. 
We note that the discrepancy in S/N between HARPS and NIRPS spectra can make it difficult to find correlations between indicators extracted from the two instruments. 
We explored how the performance of the NIR indices depends on stellar parameters, including effective temperature, metallicity and chromospheric activity level, as well as on observational properties.
A key aspect of this analysis was the definition of the bandpasses used to compute the NIR indices. We compared a fixed bandpass approach with a star-by-star optimization of the central bandpass. While the fixed bandpass led to a limited number of detections, the star-optimized bandpasses significantly improved both the recovery of correlations with reference indicators and of the stellar rotation period. 
Several NIR lines, particularly \ion{K}{i} at 12 525\,{\AA} and \ion{Mn}{i} at 12 903\,{\AA}, were found to perform well under specific conditions (e.g., $T_\text{eff}<3400$ K, H$\alpha$ active, $N_\text{obs, NIRPS}>50$). The list of optimal bandpasses derived in this work provides a practical reference for future studies.

No single NIR index was found to robustly trace stellar activity across the entire sample. Instead, the performance of individual indices depends on stellar properties and data quality, with trends observed with effective temperature, metallicity, activity level and number of observations. 
Understanding the underlying astrophysical mechanisms that drive these trends was beyond the scope of this work, as our goal was to catalog the practical capabilities of the NIR indices studied as activity tracers. Expanding the stellar sample and combining empirical analyses with theoretical modeling will be important steps towards fully exploiting these NIR activity indicators.

Building on the bandpass optimization developed in this work, we introduced {\tt AMATERASU}, designed to efficiently scan bandpass definitions and identify potential activity signatures through periodogram analysis. 
Although developed with NIR absorption lines in mind, it is adaptable to optical spectra and provides a fast framework to assess whether observed periodicities may be related to stellar activity. In the future, it would be interesting to perform a comprehensive comparative analysis between different tools (e.g., {\tt AMATERASU}, {\tt ACTIN}, {\tt iSTARMOD}).

\begin{acknowledgements}
Based on observations collected at the European Southern Observatory under ESO programme(s) 111.251P.001, 112.25NZ.001 and 112.25NZ.002 (PI: F. Bouchy).
TM, JGd, ED-M, NCS, EC \& SCB  acknowledge the support from FCT - Funda\c{c}\~ao para a Ci\^encia e a Tecnologia through national funds under the research grant UID/04434/2025 (DOI 10.54499/UID/04434/2025). 
This work was supported by FCT - Fundação para a Ciência e Tecnologia, I.P. by project reference 2025.00631.BD and DOI identifier \href{https://doi.org/10.54499/2025.00631.BD}{10.54499/2025.00631.BD}.
We acknowledge financial support from the Agencia Estatal de Investigaci\'on (AEI/10.13039/501100011033) of the Ministerio de Ciencia, Innovaci\'on y Universidades and the European Regional Development Fund ``A way of making Europe'' through projects 
  RYC2024-050707-I,       
  PID2023-149982NB-I00,       
  RYC2022-035854-I,       
  PID2023-150468NB-I00,
  PID2020-117493GB-I00,    
and the Centre of Excellence ``Severo Ochoa'' awards to the Instituto de Astrof\'isica de Canarias (CEX2025-001609-S).
ED-M and ST acknowledge the support by the PIE project 20245AT026 funded by CSIC.
Co-funded by the European Union (ERC, FIERCE, 101052347). Views and opinions expressed are however those of the author(s) only and do not necessarily reflect those of the European Union or the European Research Council. Neither the European Union nor the granting authority can be held responsible for them.
XDe \& TF  acknowledge funding from the French ANR under contract number ANR\-24\-CE49\-3397 (ORVET), and the French National Research Agency in the framework of the Investissements d'Avenir program (ANR-15-IDEX-02), through the funding of the ``Origin of Life'' project of the Grenoble-Alpes University.
Y.G.C.F. acknowledges funding from the Swiss National Science Foundation (SNSF) through project P500PN\_217951.
NN acknowledges financial support by Light Bridges S.L, Las Palmas de Gran Canaria.
NN acknowledges funding from Light Bridges for the Doctoral Thesis ``Habitable Earth-like planets with ESPRESSO and NIRPS'', in cooperation with the Instituto de Astrof\'isica de Canarias, and the use of Indefeasible Computer Rights (ICR) being commissioned at the ASTRO POC project in the Island of Tenerife, Canary Islands (Spain). The ICR-ASTRONOMY used for his research was provided by Light Bridges in cooperation with Hewlett Packard Enterprise (HPE).
NJC, CC, LMa, RD, \'EA, RA \& JPW  acknowledge the financial support of the FRQ-NT through the Centre de recherche en astrophysique du Qu\'ebec as well as the support from the Trottier Family Foundation and the Trottier Institute for Research on Exoplanets.
KAM  acknowledges support from the Swiss National Science Foundation (SNSF) under the Postdoc Mobility grant P500PT\_230225.
This work has been carried out within the framework of the NCCR PlanetS supported by the Swiss National Science Foundation under grants 51NF40\_182901 and 51NF40\_205606.
ASM   acknowledges financial support from the Spanish Ministry of Science and Innovation (MICINN) under the 2024 Ram\'on y Cajal program MICINN RYC2024-050707-I.
AKS  acknowledges financial support from La Caixa Foundation (ID 100010434) under the grant LCF/BQ/DI23/11990071.
Research activities of the Board of Observational and Instrumental Astronomy at the Federal University of Rio Grande do Norte (NAOS) are supported by continuous grants from the Brazilian funding agency CNPq. This study was financed in part by the Coordena\c{c}\~ao de Aperfei\c{c}oamento de Pessoal de N\'ivel Superior -- Brasil (CAPES) -- Finance Code 001, and by the program CAPES/Print.
LMa, RD \& \'EA  acknowledges support from Canada Foundation for Innovation (CFI) program, the Universit\'e de Montr\'eal and Universit\'e Laval, the Canada Economic Development (CED) program and the Ministere of Economy, Innovation and Energy (MEIE).
RC acknowledges support from the Canada Research Chairs Program and the Natural Sciences and Engineering Research Council of Canada (NSERC).
XDu acknowledges the support from the European Research Council (ERC) under the European Union’s Horizon 2020 research and innovation programme (grant agreement SCORE No 851555) and from the Swiss National Science Foundation under the grant SPECTRE (No 200021\_215200).
JRM acknowledges CNPq research fellowships (Grant No. 308928/2019-9).
GAW is supported by a Discovery Grant from the Natural Sciences and Engineering Research Council (NSERC) of Canada.
SCB acknowledges the support from Funda\c{c}\~ao para a Ci\^encia e Tecnologia (FCT) in the form of a work contract through the Scientific Employment Incentive program with reference 2023.06687.CEECIND and DOI \href{https://doi.org/10.54499/2023.06687.CEECIND/CP2839/CT0002}{10.54499/2023.06687.CEECIND/CP2839/CT0002.}
RA acknowledges the Swiss National Science Foundation (SNSF) support under the Post-Doc Mobility grant P500PT\_222212 and the support of the Institut Trottier de Recherche sur les Exoplan\`etes (IREx).
BLCM acknowledge CAPES postdoctoral fellowships and CNPq research fellowships (Grant No. 305804/2022-7) and Universal (grant no. 408100/2025-7).
\end{acknowledgements}

\bibliographystyle{aa} 
\bibliography{bib} 

\appendix

\onecolumn
\begin{landscape}
\section{Observation log}
\label{appendix:appendix_a}

\begin{table*}[h!]
    \centering
    \caption{Observation log for the 20 stars studied.}
    \label{tab:obs_log}
    \small
\begin{tabular}{lccccllcccccllc}
    \hline 
    \hline
\multirow{2}{*}{Star} & \multicolumn{6}{c}{HARPS} & \multicolumn{6}{c}{NIRPS} \\ 
                      & $N_ \mathrm{obs}$ & $t_ \mathrm{exp}$ [s] & $\langle S/N\rangle$ & $t_ \mathrm{span}$ [d] & Start date & End date & & $N_ \mathrm{obs}$ & $t_ \mathrm{exp}$ [s] & $\langle S/N\rangle$ & $t_ \mathrm{span}$ [d] & Start date & End date &  $N_\mathrm{common}$ \\ \hline
Gl 1                  & 94  & 120 & 29  & 511  &  2023 July 20 & 2024 December 12 & &88  & 123 & 158 & 517  &  2023 July 20 & 2024 December 18 & 80 \\
Gl 229                & 38  & 900 & 113 & 424  & 2023 December 9 & 2025 February 5 & &42  & 301 & 291 & 441  & 2023 November 22 & 2025 February 5 & 38 \\
Gl 285                & 50  & 540 & 21  & 437  & 2023 December 5 & 2025 February 14 & &71  & 178 & 102 & 457  & 2023 November 15 & 2025 February 14 & 50 \\
Gl 406                & 36  & 900 & 5   & 670  & 2023 April 7 & 2025 February 5 & &41  & 223 & 88  & 670  & 2023 April 7 & 2025 February 5 & 36 \\
Gl 496.1               & 25  & 900 & 79  & 369 & 2023 April 2 & 2024 April 5 & & 27  & 301 & 158 & 451  & 2023 April 2 & 2024 June 26 & 24 \\
Gl 550.3                & 21  & 900 & 37  & 440 & 2015 August 16 & 2024 June 17 & &21  & 301 & 79  & 440  & 2023 April 4 & 2024 June 17 & 21 \\
Gl 551                & 132 & 400 & 12  & 533  & 2023 April 2 & 2024 September 15 && 137 & 201 & 186 & 533  & 2023 April 2 & 2024 September 15 & 127 \\
Gl 581                & 79  & 900 & 33  & 533  & 2023 April 2 & 2024 September 15 && 82  & 451 & 155 & 533  & 2023 April 2 & 2024 September 15 & 78 \\
Gl 643                & 37  & 900 & 21  & 526  & 2023 April 2 & 2024 September 9 && 53  & 451 & 94  & 533  & 2023 April 2 & 2024 September 16 & 37 \\
Gl 682                & 66  & 800 & 22  & 546  & 2023 April 2 & 2024 September 29 && 68  & 201 & 101 & 546  & 2023 April 2 & 2024 September 29 & 65 \\
Gl 707                & 51  & 360 & 55  & 505  & 2023 June 1 & 2024 October 18 && 52  & 178 & 123 & 505  & 2023 June 1 & 2024 October 18 & 50 \\
Gl 717                & 31  & 900 & 34  & 481  & 2023 June 2 & 2024 September 25 && 31  & 451 & 83  & 481  & 2023 June 2 & 2024 September 25 & 30 \\
Gl 729                & 21  & 540 & 23  & 154  & 2024 April 28 & 2024 September 29 && 21  & 178 & 113 & 154  & 2024 April 28 & 2024 September 29 & 20\\
Gl 832                & 39  & 240 & 44  & 152  & 2023 June 1 & 2023 October 31 && 40  & 123 & 151 & 176  & 2023 June 1 & 2023 November 24 & 36 \\
GJ 3379               & 65  & 900 & 22  & 465  & 2023 October 31 & 2025 February 7 && 71  & 301 & 117 & 465  & 2023 October 31 & 2025 February 7 & 65 \\
GJ 3618               & 55  & 900 & 4   & 427  & 2023 April 7 & 2024 June 7 && 75  & 897 & 87  & 670  & 2023 April 7 & 2025 February 5 & 54 \\
GJ 3737               & 91  & 900 & 10  & 678  & 2023 April 2 & 2025 February 8 && 84  & 897 & 105 & 678  & 2023 April 2 & 2025 February 8 & 76 \\
Barnard's star                & 84  & 360 & 30  & 500  & 2023 May 5 & 2024 September 16 && 89  & 123 & 152 & 513  & 2023 May 5 & 2024 September 29 & 81 \\
LP 804-27             & 29  & 900 & 23  & 532 & 2019 July 27 & 2024 September 16 && 28  & 451 & 104 & 532  & 2023 April 3 & 2024 September 16 & 28 \\
Smethells 20         & 40  & 500 & 11  & 441  & 2023 June 26 & 2024 September 9 && 72  & 502 & 48  & 485  & 2023 June 1 & 2024 September 28 & 40 \\ \hline
\end{tabular}
\begin{minipage}{24cm}
\vspace{0.2cm}
\textbf{Notes.}  N$_\text{obs}$ is the number of observations; t$_\text{exp}$ is the median exposure time; $\langle S/N\rangle$ is the median signal-to-noise ratio of the observations (median S/N at 5500\,{\AA} for HARPS and median of all spectral orders for NIRPS); t$_\text{span}$ is the time span of observations; $N_\text{common}$ is the number of nights where there were both HARPS and NIRPS observations.
\end{minipage}

\end{table*}
\end{landscape}

\newpage
\pagebreak

\onecolumn

\section{Stellar parameters}
\label{appendix:appendix_b}

The rotation periods found in the literature are reported in Table \ref{tab:prot_lit}.
The effective temperatures, metallicities, and pEW(H$\alpha$) for all stars in our sample are described in Table \ref{tab:stellar_params}. This table also lists the rotation period search windows, devised taking into account the literature values in Table \ref{tab:prot_lit} and the analysis of known activity indicators done in Appendix \ref{appendix:appendix_d}, as well as the activity indices that detected the rotation period. 
For Gl 729, we did not consider the period from \cite{2017A&A...600A..13A}, as it was obtained through a calibration of other literature values and is inconsistent with other literature rotation periods.

\begin{table*}[h!]
    \centering
    \caption{Rotation period, in days, for each star as found in the literature.}
    \small
    \label{tab:prot_lit}
    \begin{tabular}{llllllll}
    \hline \hline
    Star           & \multicolumn{6}{c}{Literature $P_\text{rot}$ [d]} & Reference              \\ \hline
    Gl 1           & 60.1 $\pm$ 5.7     & 56.8 $\pm$ 5.6     &                    &                    &                    &                    & a, b                   \\
    Gl 229         & 27.3 $\pm$ 0.2     & 27.3 $\pm$ 0.1     & 26.7 $\pm$ 2.4     &                    &                    &                    & c, d, b                \\
    Gl 285         & 2.78 $\pm$ 0.01    & 2.77               & 2.78               &                    &                    &                    & c, e, f                \\
    Gl 406         & 2.704 $\pm$ 0.003  & 2.6 $\pm$ 0.2      & 2.698              &                    &                    &                    & c, g, h                \\
    Gl 496.1       & 43.9 $\pm$ 0.2     &                    &                    &                    &                    &                    & d                      \\
    Gl 550.3       & 41.2 $\pm$ 0.4     &                    &                    &                    &                    &                    & i                      \\
    Gl 551         & 84.35 $\pm$ 0.90   & 116.6 $\pm$ 0.7    & 86.4 $\pm$ 2.5     & 85.1 $\pm$ 1.2     & 83.2 $\pm$ 0.1     & 84.5 $\pm$ 0.9     & j, a, k, g, d, l       \\
    Gl 581         & 132.5 $\pm$ 6.3    & 141.6 $\pm$ 3.5    & 130 $\pm$ 2        & 148.1 $\pm$ 0.9    &                    &                    & a, g, m, k             \\
    Gl 643         & 6.52 $\pm$ 0.01    &                    &                    &                    &                    &                    & c                      \\
    Gl 682         & 82                 &                    &                    &                    &                    &                    & n                      \\
    Gl 707         & 11.6 $\pm$ 0.1     & 22                 &                    &                    &                    &                    & o, p                   \\
    Gl 717         & 25 $\pm$ 0.3       &                    &                    &                    &                    &                    & k                      \\
    Gl 729         & 2.848 $\pm$ 0.001  & 2.869              &                    &                    &                    &                    & q, r                   \\
    Gl 832         & 45.7 $\pm$ 9.3     & 50                 & 37.5 $\pm$ 1.5     & 39.2 $\pm$ 9.4     &                    &                    & a, n, s, b             \\
    GJ 3379        & 1.809              & 1.800              &                    &                    &                    &                    & f, t                   \\
    GJ 3618        & ...                &                    &                    &                    &                    &                    & ...                    \\
    GJ 3737        & 241.913            & 122.806            & 151                &                    &                    &                    & u, v, n                \\
    Barnard's star & 142 $\pm$ 9        & 145 $\pm$ 15       & 148.6 $\pm$ 0.1    & 137 $\pm$ 5        & 136 $\pm$ 13       & 149.1 $\pm$ 0.6    & w, x, a, y, z, k       \\
    LP 804-27      & 42                 &                    &                    &                    &                    &                    & aa                     \\
    Smethells 20   & 5.39               &                    &                    &                    &                    &                    & ab                     \\ \hline
    \end{tabular}
\end{table*}
\begin{minipage}{17.8cm}
\small
\vspace{-0.3cm}
\textbf{Notes.} References:
    (a) \cite{2015MNRAS.452.2745S}, (b) \cite{2017MNRAS.468.4772S}, (c) \cite{2019A&A...621A.126D}, (d) \cite{2016A&A...595A..12S}, (e) \cite{2012AcA....62...67K},
    (f) \cite{2016ApJ...821...93N}, (g) \cite{2023ApJ...949...51I}, (h) \cite{2023AJ....166...16P}, (i) \cite{2018MNRAS.480...35Z}, (j) \cite{2025A&A...700A..11S},
    (k) \cite{2023ApJ...954L..50E}, (l) \cite{2022A&A...658A.115F}, (m) \cite{2014Sci...345..440R}, (n) \cite{2017A&A...600A..13A}, (o) \cite{2022A&A...667A..63Z},
    (p) \cite{2011MNRAS.416.2233H}, (q) \cite{2020A&A...644A...2I}, (r) \cite{2007AcA....57..149K}, (s) \cite{2022A&A...664A..64G}, (t) \cite{Revilla},
    (u) \cite{2022ApJ...929...80B}, (v) \cite{2018AJ....156..217N}, (w) \cite{2024A&A...690A..79G}, (x) \cite{2019MNRAS.488.5145T}, (y) \cite{2023A&A...672A..52F},
    (z) \cite{2023MNRAS.525.2015D}, (aa) \cite{2018MNRAS.480.2153D}, (ab) \cite{2020JOSS....5.2347F}.
    
    The values are not exhaustive -- for example, for Gl 551 and Barnard's star we truncated to six values. 
    No value was found for GJ 3618. 
\end{minipage}

\begin{table}[h!]
    \centering
    \caption{Stellar parameters and $P_\text{rot}$ search windows for all stars in the sample.
    }
    \small
    \label{tab:stellar_params}
    \begin{tabular}{lcclccl}
    \hline \hline
    Star          & \begin{tabular}[c]{@{}c@{}}$T_\text{eff}$\\ {[K]}\end{tabular}
& \begin{tabular}[c]{@{}c@{}}{[Fe/H]}\\ {[dex]}\end{tabular}
& Source
& \begin{tabular}[c]{@{}c@{}}pEW(H$\alpha$)\\ {[Å]}\end{tabular}
& \begin{tabular}[c]{@{}c@{}}$P_\text{rot}$ window\\ {[d]}\end{tabular} &
Indices that detected $P_\text{rot}$\\ \hline
    Gl 1          & 3577 $\pm$ 96  & $-$0.352 $\pm$ 0.111 & This work & 0.315           & [50, 70] &  1, 3, 6-8, 10, 15, 17    \\
    Gl 229        & 3782 $\pm$ 91  & $-$0.023 $\pm$ 0.111 & This work & 0.467           & [20, 35] &  19              \\
    Gl 285        & 3202 $\pm$ 147 & $-$0.036 $\pm$ 0.134 & This work & $-$7.893 $^\text{(a)}$           & [2, 3.5] & 3, 4, 6, 11, 12, 14, 16, 17, 19-21   \\
    Gl 406        & 2815 $\pm$ 131 & 0.055 $\pm$ 0.127  & This work & $-$9.379 $^\text{(a)}$          & [2, 3.5] &           ...    \\
    Gl 496.1       & 4462 $\pm$ 145 & $-$0.240 $\pm$ 0.060 & SWEET-Cat & 0.651           & [30, 50]  &   3, 8           \\
    Gl 550.3        & 4103 $\pm$ 25  & 0.000 $\pm$ 0.030  & SWEET-Cat  & 0.541           & [35, 50]  &  ...           \\
    Gl 551        & 2728 $\pm$ 110 & $-$0.115 $\pm$ 0.112 & SWEET-Cat & $-$1.848 $^\text{(a)}$           & [70, 115] &         All but 7, 8, 18     \\
    Gl 581        & 3383 $\pm$ 91  & $-$0.165 $\pm$ 0.110 & This work & 0.196           & [125, 150] &  All but 5, 9, 14, 18, 24, 25, 27 \\
    Gl 643        & 3277 $\pm$ 97  & $-$0.251 $\pm$ 0.113 & This work & 0.168           & [5, 8]  &  ...            \\
    Gl 682        & 3185 $\pm$ 96 & $-$0.095 $\pm$ 0.112 & This work & 0.072           & [70, 110]  & 3, 8, 11, 12, 15-17, 20, 21  \\
    Gl 707        & 4014 $\pm$ 116 & 0.385 $\pm$ 0.142  & This work & 0.617           & [10,13], [20,30]  & 1, 8, 18   \\
    Gl 717        & 4648 $\pm$ 222 & $-$0.360 $\pm$ 0.080 & SWEET-Cat & 0.675           & [20, 30]  &  ...           \\
    Gl 729        & 3300 $\pm$ 127 & $-$0.326 $\pm$ 0.125 & This work & $-$1.919 $^\text{(a)}$         & [2, 3.5]  &  2           \\
    Gl 832        & 3582 $\pm$ 91  & $-$0.141 $\pm$ 0.111 & This work & 0.375           & [30, 50]    &   1        \\
    GJ 3379       & 3286 $\pm$ 149 & $-$0.169 $\pm$ 0.141 & This work & $-$2.701 $^\text{(a)}$         & [1.5, 3]    &      ...    \\
    GJ 3618       & 2939 $\pm$ 115 & $-$0.643 $\pm$ 0.117 & This work & 0.039           & ...   &   ...          \\
    GJ 3737       & 3126 $\pm$ 98  & $-$0.326 $\pm$ 0.113 & This work & 0.004          & \begin{tabular}[c]{@{}c@{}}{[110,130], [140,160], }\\ {[230,250]}\end{tabular} & 20, 22    \\
    Barnard's star        & 3242 $\pm$ 96  & $-$0.541 $\pm$ 0.114 & This work & 0.158           & [130, 160]  & 20           \\
    LP 804-27     & 3491 $\pm$ 94 & 0.266 $\pm$ 0.111  & This work & 0.318           & [35, 50]  &     ...         \\
    Smethells 20  & 3557 $\pm$ 135 & 0.146 $\pm$ 0.147 & This work & $-$2.456 $^\text{(a)}$          & [4, 7]   &  12, 17, 19-21, 24, 26 \\ \hline    
    \end{tabular}
    \end{table}
\begin{minipage}{17.5cm}
\vspace{-0.3cm}
\small
\textbf{Notes.}
Indices key: 1 - H$\alpha$, 2 - \ion{Na}{i}, 3 - NIRPS CCF FWHM, 4 - \ion{Ti}{i} (a), 5 - U10, 6 - \ion{Ti}{i} (b), 7 - \ion{He}{i} (a), 8 - \ion{He}{i} (bc), 9 - \ion{Cr}{i}, 10 - \ion{Fe}{i} (a), 11 - \ion{Fe}{i} (b), 12 - \ion{K}{i} (a), 13 - \ion{Fe}{i} (c), 14 - \ion{Mg}{i}, 15 - \ion{Fe}{i} (d), 16 - \ion{K}{i} (b), 17 - \ion{K}{i} (c), 18 - Pa$\beta$, 19 - \ion{Ti}{i} (c), 20 - \ion{Mn}{i} (a), 21 - \ion{Al}{i}, 22 - \ion{Mn}{i} (b), 23 - \ion{Ca}{i}, 24 - \ion{Ti}{i} (d), 25 - U15, 26 - U16, 27 - U17. 

$^\text{(a)}$: H$\alpha$ active stars.

The two NIR detections for GJ 707 fall in the same P$_\text{rot}$ window, whereas the two detections for GJ 3737 fall in different windows.
\end{minipage}

\newpage
\pagebreak
\twocolumn
\section{NIR line profile parameters from master spectra}
\label{appendix:appendix_c}

To extract the individual line profile parameters of the NIR lines, such as the FWHM, depth and equivalent-width (EW), we employed ARES \citep{Sousa2007,Sousa2015}, an automatic code that measures the line profile parameters of selected absorption lines in an input spectrum.
ARES computes the EW of spectral lines by fitting Gaussian profiles to a normalized spectrum. It requires a one-dimensional reduced and Doppler-corrected spectrum, a list of spectral lines and input parameters, such as computation wavelength interval (\texttt{space}), minimum EW (\texttt{miniline}), noise control settings and output file specifications. 
ARES selects a spectral region around each line, determines the continuum iteratively using a second-order polynomial scaled by a user defined rejection parameter (\texttt{rejt}), and fits each line to a Gaussian profile to compute its EW.
To identify spectral lines, ARES computes the first three derivatives of the profile and applies numerical smoothing to reduce noise, controlled by the \texttt{smoothder} parameter. 
To avoid misidentifying blended features, the \texttt{lineresol} parameter sets a minimum separation between detected lines. 
Table \ref{tab:ares_params} shows the input parameters in ARES. 
We tried different combinations of smoothder and space, and settled for 4 and 10 Å, respectively. 
Additionally, we clipped all fits where the error in EW is over 30\% of the fitted EW, as the EW error serves as a preliminary indicator of poor measurements.

\begin{table}[h]
\centering
\caption{Parameters used in ARES.}
\label{tab:ares_params}
\begin{tabular}{lll}
\hline \hline
Parameter & Value                               & Unit         \\ \hline
$\lambda_i$        & 10000                               &\,{\AA}            \\
$\lambda_f$        & 18000                               &\,{\AA}            \\
smoothder & 4                                   & ... \\
space     & 10                                  &\,{\AA}            \\
rejt      & {[}11750,11765{]};{[}11805,11815{]} &\,{\AA}            \\
lineresol & 0.1                                 &\,{\AA}            \\
miniline  & 2                                   & m{\AA}           \\ \hline
\end{tabular}
\end{table}
\begin{minipage}{8cm}
\vspace{-0.3cm}
\small
\textbf{Notes.}
 $\lambda_i$ and $\lambda_f$ are the initial and final wavelengths of the interval to search for the lines.
\end{minipage}

\section{Activity analysis with known indicators}
\label{appendix:appendix_d}

\subsection{H$\alpha$06 vs H$\alpha$16}
\label{subappendix:halpha}

\cite{GomesdaSilva2022} showed that, for FGK stars, using a narrower central bandpass of 0.6\,{\AA} instead of a wider one of 1.6\,{\AA} optimized its correlation with \ion{Ca}{ii} H\&K. 
\cite{GomesdaSilva2025} analyzed the same data we have for Gl 551 and Gl 581 and found that both versions of the H$\alpha$ index could detect their $P_\text{rot}$ and had a Pearson correlation coefficient very close to 1 between them, suggesting that both versions of the index are affected by the same activity phenomena, as opposed to what was seen for FGK dwarfs \citep{GomesdaSilva2014, GomesdaSilva2022}. 

\begin{figure}[t!]
    \centering
    \includegraphics[width=\linewidth]{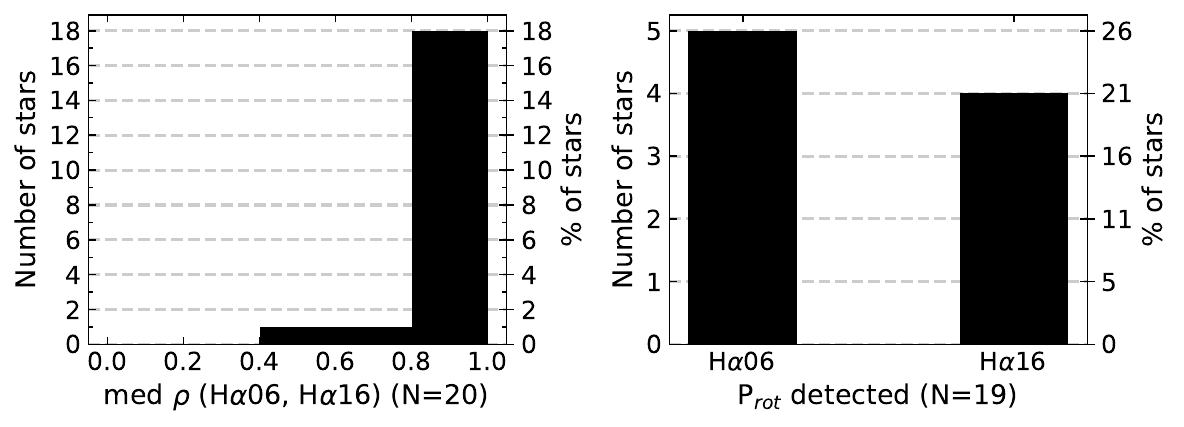}
    \caption{Left panel: distribution of Spearman correlations between H$\alpha$06 and H$\alpha16$. 
    Right panel: counts of $P_\text{rot}$ detections using either index for 19 stars, excluding GJ 3618.}
    \label{fig:Ha06_Ha16}
\end{figure}

To further test this hypothesis, we computed both indices with \texttt{ACTIN}, the bootstrapped Spearman rank correlation coefficients between them and GLS periodograms for all the stars.
We selected the H$\alpha06$ and H$\alpha16$ periodogram peaks with FAP < 0.1\% and that were contained in the search windows as periods compatible with the $P_\text{rot}$.
We excluded GJ 3618 from the rotation period analysis, as we did not find any value for its rotation period in the literature nor did we find any clear signal in the periodograms of the known indicators.
Figure \ref{fig:Ha06_Ha16} shows that almost all correlations are significant, with the exception of GJ 3618, with a median $p$-value of 0.2\%. 
Nevertheless, all other correlations are positively strong, with 18 stars having median $\rho_S > 0.8$.
H$\alpha$06 shows one more $P_\text{rot}$ detection than H$\alpha$16: Gl 832, where the indices detected similar periods, 35 d and 36.8 d, respectively, but with different FAP, 0.0136\% and 0.94\%, respectively.
In total, the number of $P_\text{rot}$ detections is at most 26\%, possibly due to low number of observations for several stars and/or low S/N in HARPS data. 

Since both indices present similar results for our sample and H$\alpha$06 seems to be more appropriate for FGK stars, we propose to use the H$\alpha$06 index as the standard H$\alpha$ activity indicator for both M and FGK dwarfs. Using the same bandpass allows for direct comparison of activity levels between these spectral types, once the appropriate bolometric corrections are applied. 

\begin{figure}[t!]
    \centering
    \includegraphics[width=\linewidth]{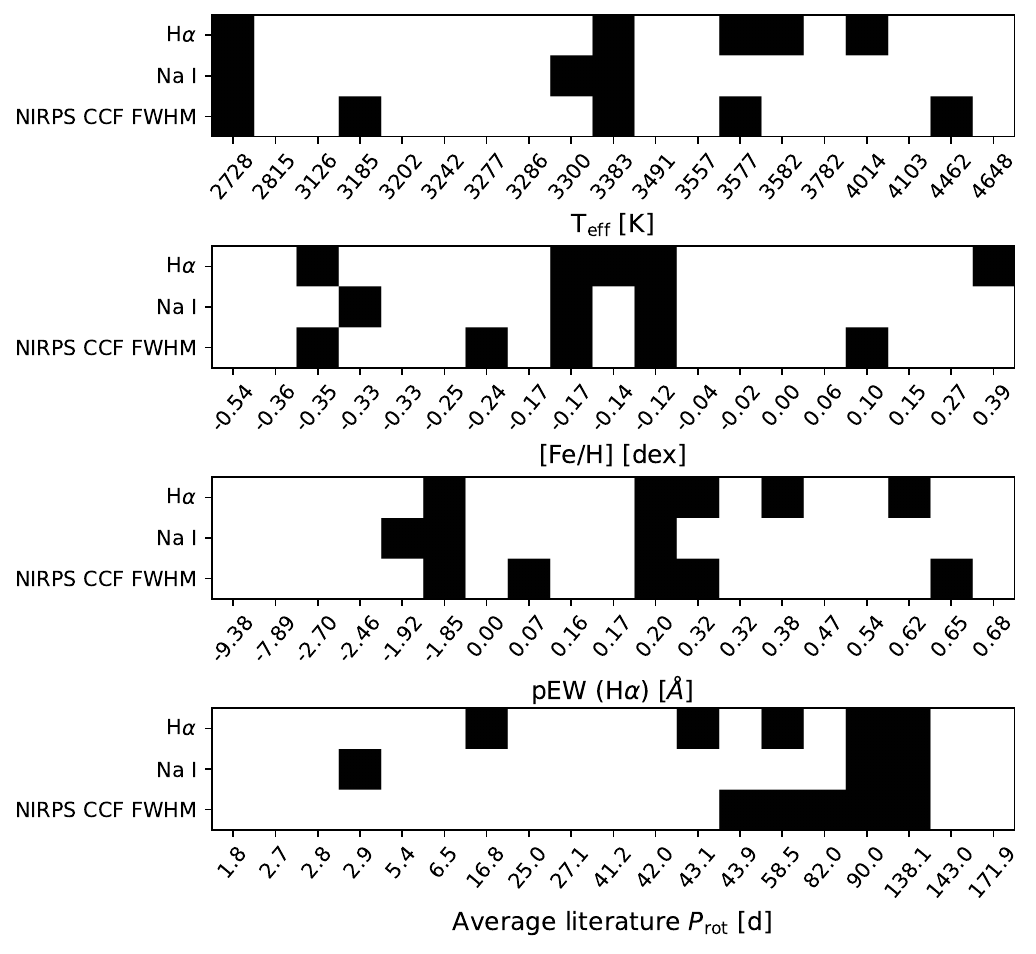}
    \caption{Rotation period detections with each reference activity indicator, as a function of $T_\text{eff}$, [Fe/H], pEW(H$\alpha$) and average literature $P_\text{rot}$. 
    Black squares indicate detection and blank squares indicate no detection.}
    \label{fig:known_indices_prot_detection}
\end{figure}

\subsection{Rotation period detection}

\begin{figure}[t!]
    \centering
    \begin{subfigure}{\linewidth}
        \centering
        \includegraphics[width=\linewidth]{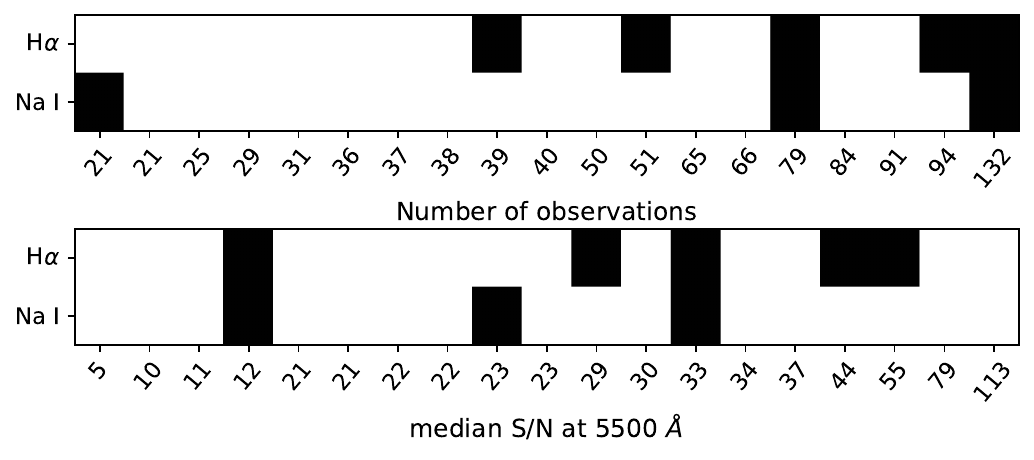}
        \caption{H$\alpha$ and \ion{Na}{i}.}
    \end{subfigure}
    
    \vspace{0.3cm} 
    
    \begin{subfigure}{\linewidth}
        \centering
        \includegraphics[width=\linewidth]{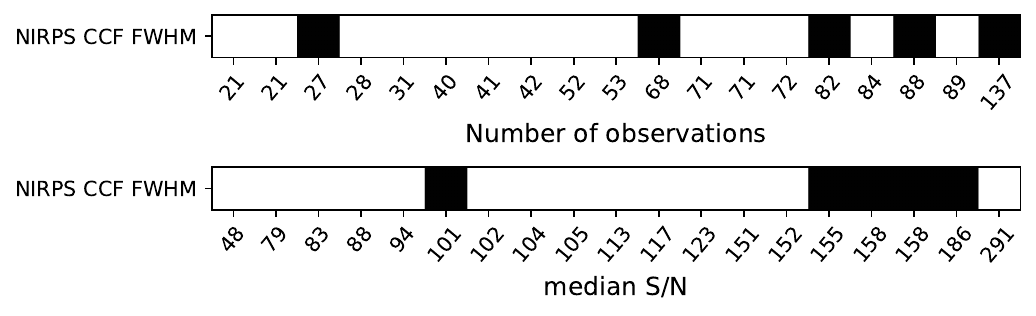}
        \caption{NIRPS CCF FWHM.}
    \end{subfigure}
    
    \caption{Rotation period detections with each reference activity indicator, as a function of number of observations and S/N.
    Black squares indicate detection, while blank squares indicate no detection.
    Median S/N for NIRPS observations is the median across all spectral orders.}
    \label{fig:prot_detection_observations}
\end{figure}

Figure \ref{fig:known_indices_prot_detection} shows the distribution of $P_\text{rot}$ detection by H$\alpha$, \ion{Na}{i}, and NIRPS CCF FWHM as a function of $T_\text{eff}$, [Fe/H], pEW(H$\alpha$) and average $P_\text{rot}$ reported in the literature, as listed in Table \ref{tab:prot_lit}. 
The only stars where all three reference indicators found the $P_\text{rot}$ are Gl 551 and Gl 581, also studied by \cite{GomesdaSilva2025}.
There is no clear trend with $T_\text{eff}$ and pEW(H$\alpha$), but we have more detections for lower [Fe/H] and higher average (literature) $P_\text{rot}$. 
Specifically regarding the latter, this may be due to a selection bias, as slow rotators are generally older and less active, the RV noise is lower and so they are better for planet detection and, therefore, have more observations. 
H$\alpha$ active stars tend to have short rotation periods -- in our sample, 5 out of the 6 H$\alpha$ active (pEW(H$\alpha$ < $-$0.6) stars have $P_\text{rot} < 10$ d, Gl 551 being the exception \citep{Shan2024}. 
The fact that several of the stars have a rather low number of observations scattered across a large time span may explain, at least in part, why we detect the $P_\text{rot}$ of slow rotators more easily. 
This is further observed in Fig. \ref{fig:prot_detection_observations}, where there is a clear tendency for $P_\text{rot}$ detections for stars with more observations (albeit the overall number is low). 
The same can be observed with the median S/N in the NIRPS observations, where higher S/N yields lower photon noise in the activity indices and thus improving $P_\text{rot}$ recovery.

\subsection{Correlations}

\begin{figure}[t!]
    \centering
    \includegraphics[width=\linewidth]{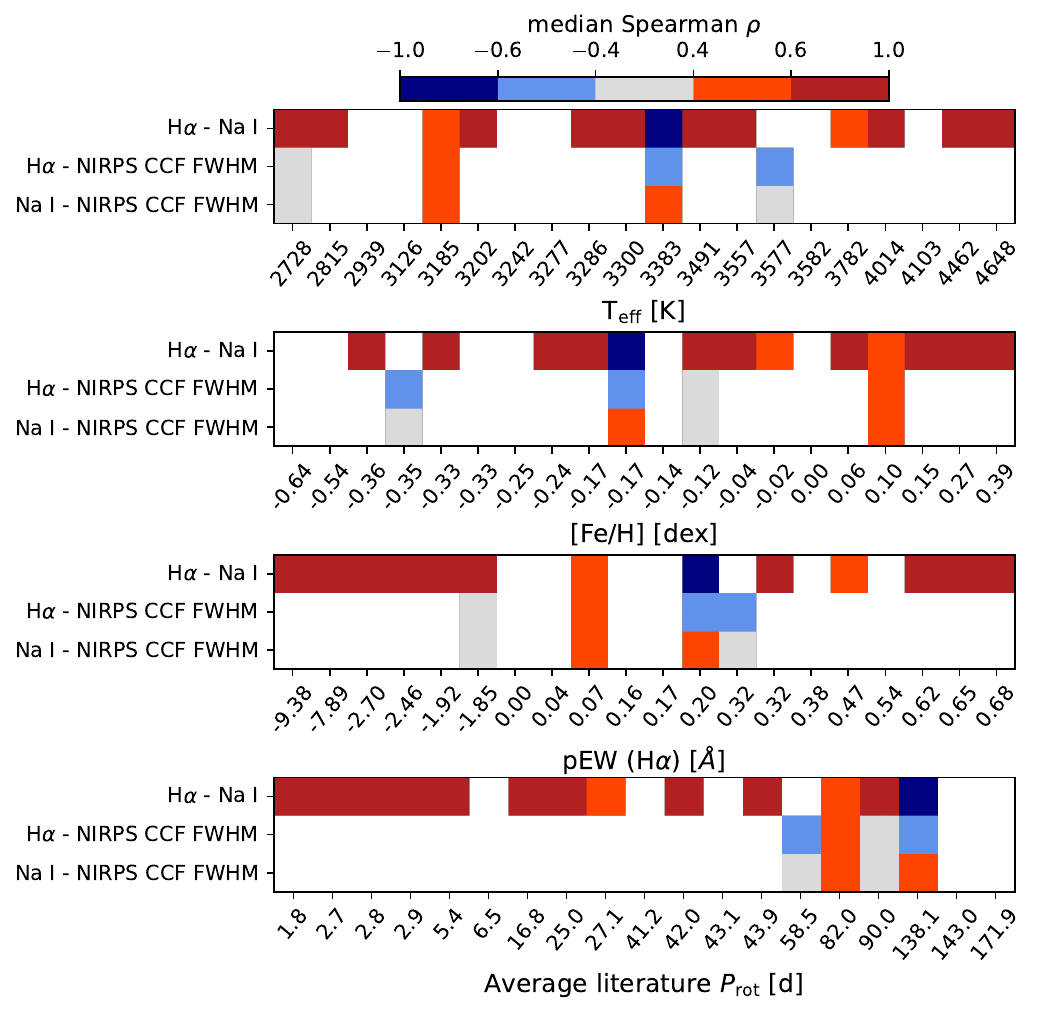}
    \caption{Map of Spearman correlations between H$\alpha$, \ion{Na}{i}, and NIRPS CCF FWHM, for $T_\text{eff}$, [Fe/H], pEW(H$\alpha$) and average literature $P_\text{rot}$.
    Last row does not include GJ 3618. 
    Colored squares indicate significant correlation (med $p$-val $\leq$ 0.5\%, 95\% $\rho$ CI $\not\ni 0$), while blank squares indicate non significant correlation.}
    \label{fig:known_indices_correlations}
\end{figure}

We also explored the correlations between H$\alpha$, \ion{Na}{i}, and NIRPS CCF FWHM and their dependency on $T_\text{eff}$, [Fe/H], pEW(H$\alpha$) and average literature $P_\text{rot}$, as shown in Fig. \ref{fig:known_indices_correlations}. 
Half of the stars show a very strong positive correlation (med $\rho_S$ > 0.6) between H$\alpha$ and \ion{Na}{i}, while one star (Gl 581) shows a very strong negative (med $\rho_S$ < $-$0.6) correlation. For in-depth analysis of this star's activity behavior, we refer to Larue et al. (under review).

The distribution of $\rho$(H$\alpha$, \ion{Na}{i}) does not show a significant tendency with stellar parameters, with the exception that all H$\alpha$ active and the most inactive stars show a very strong positive correlation between the two indicators, also seen in \cite{GomesdaSilva2011}. 
On the other side, H$\alpha$ and \ion{Na}{i} show very few strong correlations with NIRPS CCF FWHM. 
This could be a result of H$\alpha$ and \ion{Na}{i} being chromospheric activity indicators, affected by line core emission, while the CCF FWHM measures line width deformation. 
Furthermore, the first two were measured by HARPS, whose observations have lower S/N than NIRPS data. 
When looking at (literature) $P_\text{rot}$, rapid rotators tend to have strong correlations between H$\alpha$ and \ion{Na}{i}, while strong correlations between H$\alpha$ or \ion{Na}{i} with NIRPS CCF FWHM only appear in slow rotators. 
Nevertheless, we should keep in mind the discrepancy in S/N between HARPS and NIRPS spectra, as increased noise in the data can make it difficult to find correlations between indicators extracted from the different instruments. 
Additionally, the different activity indicators may find similar periods but have no significant correlations between them due to noise or if they are in different phases, meaning they are measuring different activity phenomena or are affected by the same phenomena in different amounts \citep{Meunier2009,GomesdaSilva2022}.

\newpage
\pagebreak
\clearpage
\onecolumn

\section{ACTIN input parameters and overall and optimal central bandpasses}
\label{appendix:appendix_e}

\begin{table*}[h!]
\centering
\caption{\texttt{ACTIN} parameters to compute the NIR activity indices.}
\label{tab:actin_params_final}
\begin{tabular}{lccccccc}
\\ \hline\hline
Index     & \begin{tabular}[c]{@{}l@{}}$\lambda_0$\\ {[}{\AA}{]}\end{tabular} & \begin{tabular}[c]{@{}l@{}}$\lambda_\text{R1}$\\ {[}{\AA}{]}\end{tabular} & \begin{tabular}[c]{@{}l@{}}$\Delta\lambda_\text{R1}$\\ {[}{\AA}{]}\end{tabular} & \begin{tabular}[c]{@{}l@{}}$\lambda_\text{R2}$\\ {[}{\AA}{]}\end{tabular} & \begin{tabular}[c]{@{}l@{}}$\Delta\lambda_\text{R2}$\\ {[}{\AA}{]}\end{tabular} & \begin{tabular}[c]{c}Max $\Delta\lambda$\\ {[}{\AA}{]}\end{tabular} & \begin{tabular}[c]{c}Overall $\Delta\lambda$\\ {[}{\AA}{]}\end{tabular} \\ \hline
\ion{Ti}{i} (a)  & 9 790.368                                                                           & 9 780                                                                                       & 5                                                                                                & 9 800                                                                                       & 4                                                                                                & 2                                                                                           & 0.6                                                                                            \\
U10 & 10 433.372                                                                          & 10 422.5                                                                                    & 2                                                                                                & 10 455.5                                                                                    & 2                                                                                                & 2                                                                                           & 0.5                                                                                            \\
\ion{Ti}{i} (b)  & 10 498.989                                                                          & 10 494                                                                                      & 3                                                                                                & 10 511                                                                                      & 3                                                                                                & 2                                                                                           & 0.6                                                                                            \\
\ion{He}{i} (a)  & 10 831.866                                                                          & 10 820                                                                                      & 2                                                                                                & 10 844.1                                                                                    & 3                                                                                                & 1.5                                                                                         & 0.8                                                                                            \\
\ion{He}{i} (bc) & 10 833.347                                                                          & 10 820                                                                                      & 2                                                                                                & 10 844.1                                                                                    & 3                                                                                                & 1.5                                                                                         & 0.5                                                                                            \\
\ion{Cr}{i}      & 10 908.700                                                                          & 10 901.5                                                                                    & 3                                                                                                & 10 915.5                                                                                    & 1                                                                                                & 2                                                                                           & 0.8                                                                                            \\
\ion{Fe}{i} (a)  & 11 641.442                                                                          & 11 631                                                                                      & 6                                                                                                & 11 650                                                                                      & 4                                                                                                & 3                                                                                           & 1.8                                                                                            \\
\ion{Fe}{i} (b)  & 11 693.408                                                                          & 11 681                                                                                      & 1                                                                                                & 11 715                                                                                      & 6                                                                                                & 4                                                                                           & 1.7                                                                                           \\
\ion{K}{i} (a)   & 11 772.862                                                                          & 11 758                                                                                      & 7                                                                                                & 11 806                                                                                      & 8                                                                                                & 3                                                                                           & 0.6                                                                                            \\
\ion{Fe}{i} (c)  & 11 786.493                                                                          & 11 767                                                                                      & 6                                                                                                & 11 806                                                                                      & 8                                                                                                & 2                                                                                           & 1.1                                                                                            \\
\ion{Mg}{i}      & 11 831.409                                                                          & 11 807                                                                                      & 6                                                                                                & 11 859                                                                                      & 5                                                                                                & 4                                                                                           & 0.5                                                                                            \\
\ion{Fe}{i} (d)  & 11 887.328                                                                          & 11 862                                                                                      & 4                                                                                                & 11 922                                                                                      & 5                                                                                                & 2                                                                                           & 0.5                                                                                            \\
\ion{K}{i} (b)   & 12 435.647                                                                          & 12 413.5                                                                                    & 1.5                                                                                              & 12 448                                                                                      & 3                                                                                                & 4                                                                                           & 0.8                                                                                            \\
\ion{K}{i} (c)   & 12 525.544                                                                          & 12 460                                                                                      & 3                                                                                                & 12 543                                                                                      & 3                                                                                                & 4                                                                                           & 0.7                                                                                            \\
Pa$\beta$ & 12 821.570                                                                          & 12 816                                                                                      & 2                                                                                                & 12 824.6                                                                                    & 2                                                                                                & 2                                                                                           & 0.4                                                                                            \\
\ion{Ti}{i} (c)  & 12 825.181                                                                          & 12 817                                                                                      & 3                                                                                                & 12 830                                                                                      & 3                                                                                                & 2                                                                                           & 0.2                                                                                            \\
\ion{Mn}{i} (a)  & 12 903.289                                                                          & 12 892                                                                                      & 8                                                                                                & 12 930                                                                                      & 8                                                                                                & 3                                                                                           & 1.4                                                                                            \\
\ion{Al}{i} (a)  & 13 154.345                                                                          & 13 133.5                                                                                    & 3                                                                                                & 13 165                                                                                      & 2                                                                                                & 5                                                                                           & 0.4                                                                                            \\
\ion{Mn}{i} (b)  & 13 322.609                                                                          & 13 250                                                                                      & 5                                                                                                & 13 356                                                                                      & 2                                                                                                & 2                                                                                           & 0.9                                                                                            \\
\ion{Ca}{i}      & 15 061.205                                                                          & 15 057                                                                                      & 4                                                                                                & 15 070                                                                                      & 3                                                                                                & 2                                                                                           & 0.2                                                                                           \\
\ion{Ti}{i} (d)  & 15 339.017                                                                          & 15 329                                                                                      & 5                                                                                                & 15 350                                                                                      & 5                                                                                                & 2.5                                                                                         & 0.8                                                                                            \\
U15 & 15 792.876                                                                          & 15 787                                                                                      & 5                                                                                                & 15 798                                                                                      & 4                                                                                                & 1                                                                                           & 0.2                                                                                            \\
U16 & 16 062.960                                                                          & 16 050                                                                                      & 6                                                                                                & 16 075.5                                                                                    & 1.5                                                                                              & 1                                                                                           & 1.0                                                                                            \\
U17 & 17 701.335                                                                          & 17 680                                                                                      & 13                                                                                               & 17 725                                                                                      & 8                                                                                                & 2                                                                                           & 0.3                                                                                            \\ \hline
\end{tabular}
\end{table*}
\begin{minipage}{17cm}
\vspace{-0.2cm}
\textbf{Notes.}
$\lambda_\text{central}$ is the line center in vacuum wavelength, $\lambda_\text{R1}$ and $\lambda_\text{R2}$ are the centers of the reference bands 1 and 2, $\Delta\lambda_\text{R1}$ and $\Delta\lambda_\text{R2}$ are the widths of the reference bands 1 and 2 (blue and red side of the line), Max $\Delta\lambda$ is the maximum tested bandpass and the overall $\Delta\lambda$ is the fixed central bandpass for all stars. All quantities are in\,{\AA}.
\end{minipage}

\begin{landscape}

\begin{table}[h!]
\caption{\texttt{ACTIN} optimal central bandpasses to retrieve Spearman correlations for each NIR index and each star. All quantities are in\,{\AA}.}
\label{tab:correlation_bp}
\small
\centering
\setlength{\tabcolsep}{2.6pt}
\begin{tabular}{lllllllllllllllllllllllll}
\\ \hline \hline
Star         & \ion{Ti}{i} (a) & U10 & \ion{Ti}{i} (b) & \ion{He}{i} (a) & \ion{He}{i} (bc) & \ion{Cr}{i} & \ion{Fe}{i} (a) & \ion{Fe}{i} (b) & \ion{K}{i} (a) & \ion{Fe}{i} (c) & \ion{Mg}{i} & \ion{Fe}{i} (d) & \ion{K}{i} (b) & \ion{K}{i} (c) & Pa$\beta$ & \ion{Ti}{i} (c) & \ion{Mn}{i} (a) & \ion{Al}{i} & \ion{Mn}{i} (b) & \ion{Ca}{i} & \ion{Ti}{i} (d) & U15 & U16 & U17 \\ \hline
Gl 1 & 0.6 & 1.5 & 0.3 & 0.4 & 0.2 & 0.2 & 0.8 & 1.5 & 1.1 & 0.1 & 1.6 & 0.6 & 0.5 & 0.5 & 0.5 & 0.2 & 0.1 & 0.3 & 0.9 & 1.3 & 0.6 & 0.2 & 0.6 & 0.3 \\
Gl 229 & 0.6 & 0.5 & 0.8 & 0.8 & 0.5 & 0.2 & 2.6 & 0.6 & 0.7 & 1.1 & 0.5 & 0.5 & 0.5 & 0.7 & 0.5 & 0.2 & 1.4 & 0.4 & 0.9 & 1.3 & 0.6 & 0.2 & 0.6 & 0.3 \\
Gl 285 & 0.6 & 0.5 & 0.8 & 0.8 & 0.5 & 0.2 & 2.6 & 4.0 & 3.0 & 1.8 & 0.4 & 0.6 & 0.5 & 0.4 & 0.5 & 0.8 & 1.0 & 0.4 & 0.9 & 1.3 & 0.6 & 0.6 & 0.6 & 1.0 \\
Gl 406 & 0.6 & 0.5 & 0.8 & 0.8 & 0.5 & 0.2 & 2.6 & 3.1 & 0.7 & 1.0 & 0.5 & 0.5 & 0.5 & 0.7 & 0.5 & 0.2 & 1.4 & 0.4 & 0.9 & 1.3 & 2.0 & 0.2 & 1.0 & 1.3 \\
Gl 496.1 & 0.6 & 0.5 & 0.8 & 0.8 & 0.5 & 0.2 & 2.6 & 0.1 & 0.7 & 1.1 & 2.3 & 0.5 & 0.5 & 0.7 & 0.5 & 0.2 & 1.4 & 0.4 & 0.9 & 1.3 & 0.1 & 0.2 & 0.6 & 0.3 \\
Gl 550.3  & 0.6 & 0.5 & 0.8 & 0.8 & 1.2 & 0.2 & 2.6 & 3.1 & 0.7 & 1.1 & 0.5 & 0.5 & 0.5 & 0.7 & 0.5 & 0.2 & 1.4 & 0.4 & 0.9 & 1.3 & 0.6 & 0.2 & 0.6 & 0.3 \\
Gl 551 & 1.1 & 0.7 & 0.1 & 0.8 & 0.3 & 0.9 & 2.4 & 3.1 & 0.6 & 0.1 & 0.1 & 0.7 & 0.1 & 1.4 & 0.5 & 0.2 & 0.3 & 0.1 & 0.1 & 0.1 & 0.3 & 0.2 & 0.7 & 1.5 \\
Gl 581 & 0.9 & 1.7 & 0.7 & 1.1 & 0.3 & 0.2 & 1.8 & 0.3 & 0.5 & 1.1 & 1.4 & 0.6 & 1.0 & 0.6 & 0.4 & 1.4 & 1.1 & 0.1 & 0.8 & 1.7 & 1.6 & 0.5 & 0.5 & 0.1 \\
Gl 643 & 0.6 & 0.5 & 0.8 & 0.8 & 0.5 & 0.2 & 0.7 & 1.7 & 0.4 & 0.5 & 2.4 & 0.5 & 0.5 & 0.7 & 0.5 & 0.4 & 1.4 & 0.4 & 1.0 & 1.3 & 0.6 & 0.2 & 0.9 & 0.3 \\
Gl 682 & 0.6 & 0.5 & 0.8 & 0.8 & 0.3 & 0.2 & 0.3 & 0.8 & 0.4 & 1.1 & 0.5 & 0.5 & 0.9 & 0.3 & 0.5 & 0.1 & 0.8 & 0.4 & 0.1 & 1.3 & 0.6 & 0.2 & 0.6 & 0.2 \\
Gl 707 & 0.4 & 0.5 & 0.8 & 0.8 & 0.5 & 0.1 & 2.6 & 3.1 & 0.7 & 1.1 & 0.5 & 0.5 & 0.1 & 0.7 & 0.5 & 0.2 & 0.2 & 3.9 & 0.2 & 1.3 & 1.1 & 0.2 & 0.6 & 0.3 \\
Gl 717 & 0.6 & 0.5 & 0.8 & 0.8 & 0.5 & 0.2 & 2.6 & 3.4 & 0.7 & 1.1 & 0.5 & 0.5 & 0.5 & 0.7 & 0.5 & 0.2 & 1.4 & 0.4 & 0.9 & 1.3 & 0.6 & 0.2 & 0.6 & 0.3 \\
Gl 729 & 0.6 & 0.5 & 0.8 & 0.8 & 0.5 & 0.2 & 2.6 & 3.1 & 0.7 & 1.1 & 0.5 & 0.5 & 0.5 & 0.7 & 0.5 & 0.2 & 3.0 & 0.4 & 0.9 & 1.3 & 0.6 & 0.2 & 0.6 & 1.9 \\
Gl 832 & 0.6 & 0.5 & 0.8 & 0.8 & 0.5 & 0.2 & 2.6 & 3.1 & 0.4 & 1.1 & 0.5 & 1.2 & 0.5 & 0.7 & 0.8 & 0.2 & 1.4 & 0.4 & 0.9 & 1.3 & 0.6 & 0.2 & 0.6 & 0.3 \\
GJ 3379 & 0.6 & 0.5 & 0.8 & 0.5 & 0.5 & 0.2 & 2.6 & 0.7 & 0.7 & 1.1 & 0.5 & 0.5 & 0.5 & 3.6 & 0.5 & 0.2 & 1.4 & 0.4 & 0.9 & 1.3 & 0.6 & 0.2 & 0.6 & 0.3 \\
GJ 3618 & 1.3 & 0.5 & 0.8 & 0.8 & 0.5 & 0.2 & 2.6 & 3.1 & 0.7 & 1.1 & 0.5 & 1.1 & 0.5 & 0.7 & 0.5 & 0.2 & 3.0 & 2.1 & 0.3 & 1.3 & 0.6 & 0.2 & 0.6 & 1.9 \\
GJ 3737 & 0.6 & 0.5 & 0.8 & 0.8 & 0.5 & 0.2 & 2.6 & 3.1 & 0.7 & 1.1 & 2.4 & 0.5 & 0.5 & 0.6 & 0.5 & 0.2 & 1.4 & 4.2 & 1.1 & 1.3 & 0.6 & 0.2 & 0.6 & 0.3 \\
Barnard's star & 0.6 & 0.5 & 2.0 & 0.8 & 0.8 & 0.1 & 0.2 & 4.0 & 0.4 & 1.1 & 0.5 & 1.3 & 0.5 & 1.0 & 0.5 & 0.4 & 1.4 & 0.2 & 0.9 & 1.3 & 0.1 & 0.2 & 0.6 & 0.3 \\
LP 804-27 & 0.6 & 0.5 & 0.8 & 0.8 & 0.5 & 0.2 & 3.0 & 3.1 & 0.4 & 1.0 & 0.1 & 0.5 & 4.0 & 0.7 & 0.5 & 0.2 & 1.4 & 0.4 & 0.9 & 1.3 & 0.6 & 0.2 & 0.6 & 0.3 \\
Smethells 20 & 0.6 & 0.5 & 0.8 & 0.8 & 0.5 & 0.2 & 2.4 & 3.1 & 0.7 & 1.1 & 0.5 & 0.5 & 0.5 & 0.7 & 0.5 & 0.2 & 1.4 & 0.4 & 0.9 & 0.2 & 0.6 & 0.2 & 0.6 & 0.3 \\ \hline
\end{tabular}
\end{table}

\begin{table}[h!]
\caption{\texttt{ACTIN} optimal central bandpasses to retrieve the stellar rotation period for each NIR index and each star. All quantities are in\,{\AA}.}
\label{tab:period_bp}
\small
\centering
\setlength{\tabcolsep}{2.6pt}
\begin{tabular}{lllllllllllllllllllllllll}
\\ \hline \hline
Star         & \ion{Ti}{i} (a) & U10 & \ion{Ti}{i} (b) & \ion{He}{i} (a) & \ion{He}{i} (bc) & \ion{Cr}{i} & \ion{Fe}{i} (a) & \ion{Fe}{i} (b) & \ion{K}{i} (a) & FeI(c) & \ion{Mg}{i} & \ion{Fe}{i} (d) & \ion{K}{i} (b) & \ion{K}{i} (c) & Pa$\beta$ & \ion{Ti}{i} (c) & \ion{Mn}{i} (a) & \ion{Al}{i} & \ion{Mn}{i} (b) & \ion{Ca}{i} & \ion{Ti}{i} (d) & U15 & U16 & U17 \\ \hline
Gl 1 & 0.6 & 0.5 & 0.5 & 0.9 & 0.3 & 0.2 & 0.5 & 3.1 & 3.0 & 0.1 & 0.5 & 0.7 & 0.5 & 1.5 & 0.5 & 0.2 & 0.3 & 0.4 & 0.9 & 1.3 & 0.6 & 0.2 & 0.6 & 0.3 \\
Gl 229 & 0.6 & 0.5 & 0.8 & 0.8 & 0.5 & 0.2 & 2.6 & 2.2 & 0.7 & 1.1 & 0.5 & 0.5 & 0.1 & 0.6 & 0.5 & 0.3 & 1.4 & 0.4 & 0.9 & 1.3 & 0.6 & 0.2 & 0.6 & 0.3 \\
Gl 285 & 0.3 & 0.5 & 0.1 & 0.8 & 0.5 & 0.2 & 2.6 & 3.9 & 0.3 & 0.4 & 0.5 & 0.5 & 0.5 & 0.1 & 0.5 & 0.7 & 0.4 & 0.6 & 0.9 & 1.3 & 1.5 & 0.2 & 0.6 & 0.3 \\
Gl 406 & 0.6 & 0.5 & 0.8 & 0.8 & 0.5 & 0.2 & 2.6 & 3.1 & 0.7 & 1.1 & 0.5 & 0.5 & 0.5 & 0.7 & 0.5 & 0.2 & 1.4 & 0.4 & 0.9 & 1.3 & 0.6 & 0.2 & 0.6 & 0.3 \\
Gl 496.1 & 0.6 & 0.5 & 0.8 & 0.8 & 0.5 & 0.2 & 2.6 & 3.1 & 0.7 & 1.1 & 0.5 & 0.1 & 0.5 & 0.7 & 0.5 & 0.2 & 1.4 & 0.4 & 0.9 & 1.3 & 0.6 & 0.2 & 0.6 & 0.3 \\
Gl 550.3  & 0.6 & 0.5 & 0.8 & 0.8 & 0.5 & 0.2 & 2.6 & 3.1 & 0.7 & 1.1 & 0.5 & 0.5 & 0.5 & 0.7 & 0.5 & 0.2 & 1.4 & 0.4 & 0.9 & 1.3 & 0.6 & 0.2 & 0.6 & 0.3 \\
Gl 551 & 1.3 & 0.6 & 0.9 & 0.8 & 0.5 & 0.8 & 1.5 & 1.9 & 1.2 & 0.1 & 0.2 & 0.1 & 2.2 & 0.1 & 0.5 & 0.2 & 0.2 & 0.1 & 1.2 & 0.1 & 0.2 & 0.6 & 1.0 & 0.4 \\
Gl 581 & 0.9 & 0.5 & 1.1 & 0.8 & 0.5 & 0.2 & 0.7 & 0.3 & 0.5 & 0.4 & 0.5 & 0.5 & 0.7 & 1.0 & 0.5 & 0.1 & 1.1 & 0.1 & 0.8 & 1.3 & 0.6 & 0.2 & 0.5 & 0.3 \\
Gl 643 & 0.6 & 0.5 & 0.8 & 0.8 & 0.5 & 0.2 & 2.6 & 3.1 & 0.7 & 1.1 & 0.5 & 0.5 & 0.5 & 0.7 & 0.5 & 0.2 & 1.4 & 0.4 & 0.9 & 1.3 & 0.6 & 0.2 & 0.6 & 0.3 \\
Gl 682 & 0.6 & 0.5 & 0.8 & 0.8 & 0.6 & 0.2 & 2.6 & 0.3 & 0.5 & 1.6 & 0.5 & 0.4 & 0.9 & 1.4 & 0.5 & 0.2 & 0.8 & 0.3 & 2.0 & 1.3 & 0.6 & 0.2 & 0.6 & 0.3 \\
Gl 707 & 0.6 & 0.5 & 0.8 & 0.8 & 0.3 & 0.2 & 2.6 & 3.1 & 0.7 & 0.6 & 0.5 & 0.5 & 0.5 & 0.7 & 0.4 & 0.2 & 1.4 & 0.4 & 0.9 & 1.3 & 0.6 & 0.2 & 0.6 & 0.3 \\
Gl 717 & 0.6 & 0.5 & 0.8 & 0.8 & 0.5 & 0.2 & 2.6 & 3.1 & 0.7 & 1.1 & 0.5 & 0.5 & 0.5 & 0.7 & 0.5 & 0.2 & 1.4 & 0.4 & 0.9 & 1.3 & 0.6 & 0.2 & 0.6 & 0.3 \\
Gl 729 & 0.6 & 0.5 & 0.8 & 0.8 & 0.5 & 0.2 & 2.6 & 3.1 & 0.7 & 1.1 & 0.5 & 0.5 & 0.5 & 0.7 & 0.5 & 0.2 & 1.4 & 0.4 & 0.9 & 1.3 & 0.6 & 0.2 & 0.6 & 0.3 \\
Gl 832 & 0.6 & 0.5 & 0.8 & 0.8 & 0.5 & 0.2 & 2.6 & 3.1 & 0.7 & 1.1 & 0.5 & 0.5 & 0.5 & 0.7 & 0.5 & 0.2 & 1.4 & 0.7 & 0.9 & 1.3 & 0.6 & 0.2 & 0.6 & 0.3 \\
GJ 3379 & 0.6 & 0.5 & 0.8 & 0.8 & 1.2 & 0.2 & 2.6 & 3.1 & 0.7 & 1.1 & 0.5 & 0.5 & 0.5 & 0.7 & 0.5 & 0.2 & 1.4 & 0.4 & 0.9 & 1.3 & 0.6 & 0.2 & 0.6 & 0.3 \\
GJ 3737 & 0.6 & 0.5 & 0.8 & 0.8 & 0.5 & 0.2 & 2.6 & 3.1 & 0.7 & 1.1 & 0.5 & 0.5 & 0.5 & 0.7 & 0.5 & 0.2 & 2.9 & 0.4 & 0.9 & 1.3 & 0.6 & 0.2 & 0.6 & 0.3 \\
Barnard's star & 0.6 & 0.5 & 0.8 & 0.8 & 0.5 & 0.2 & 2.6 & 3.1 & 0.7 & 1.1 & 0.5 & 0.5 & 0.5 & 0.7 & 0.5 & 0.2 & 2.4 & 0.4 & 0.9 & 1.3 & 0.6 & 0.2 & 0.6 & 0.3 \\
LP 804-27 & 0.6 & 0.5 & 0.8 & 0.8 & 0.5 & 0.2 & 2.6 & 3.1 & 0.7 & 1.1 & 0.5 & 0.5 & 0.5 & 3.3 & 0.5 & 0.2 & 1.4 & 0.4 & 0.9 & 1.3 & 0.6 & 0.2 & 0.6 & 0.3 \\
Smethells 20 & 0.6 & 0.5 & 0.8 & 0.8 & 0.5 & 0.2 & 2.6 & 3.1 & 1.7 & 1.1 & 0.5 & 2.0 & 0.5 & 1.7 & 0.7 & 0.2 & 0.3 & 0.6 & 0.9 & 1.3 & 0.3 & 0.2 & 0.9 & 0.3 \\ \hline
\end{tabular}
\end{table}

\end{landscape}

\newpage
\pagebreak

\clearpage
\twocolumn
\section{Description of {\tt AMATERASU}}
\label{appendix:appendix_f}

\subsection{Computing pEW time-series}

\begin{figure}[t!]
    \centering
    \includegraphics[width=.8\linewidth]{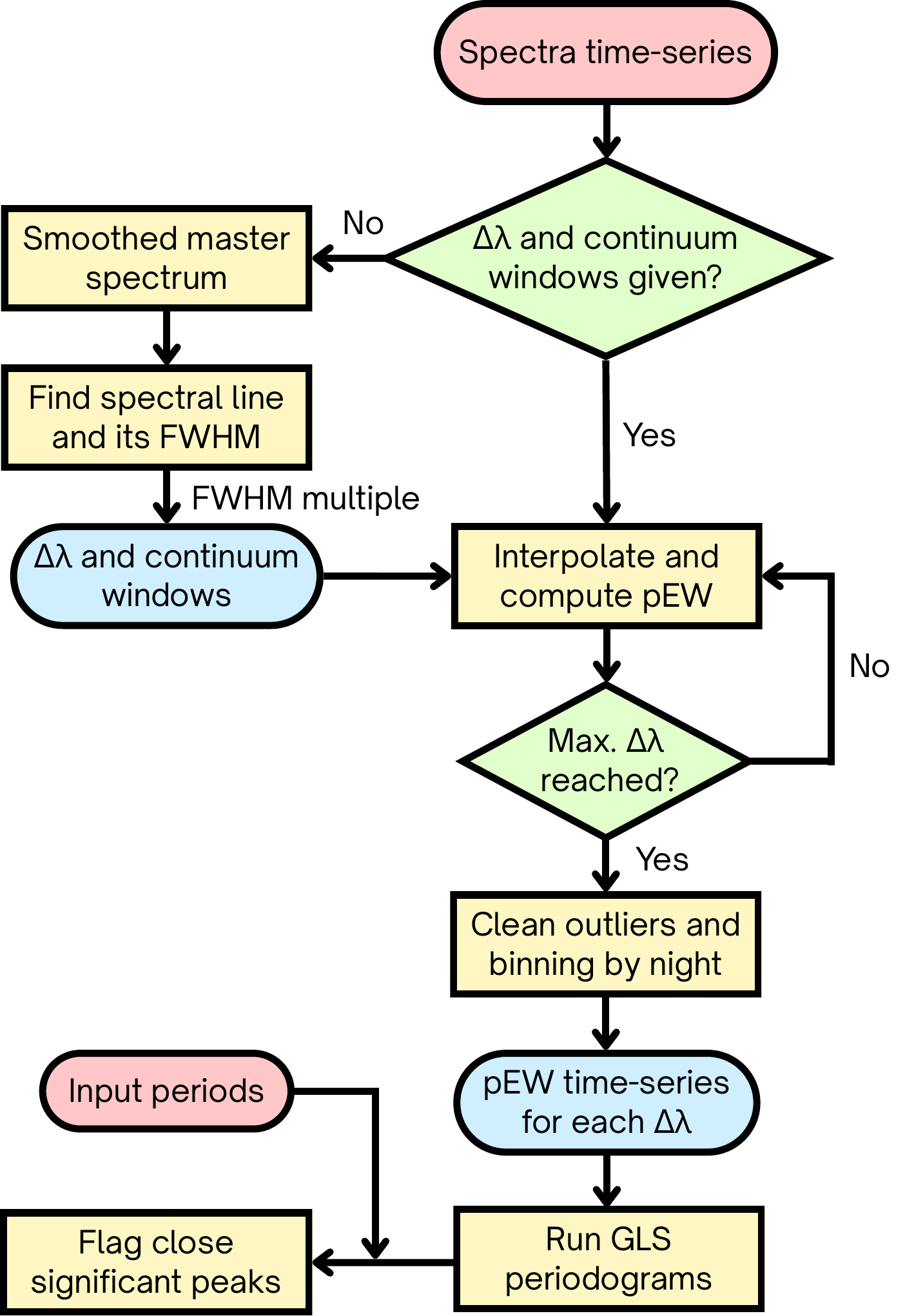}
    \caption{Flowchart of {\tt AMATERASU}.}
    \label{fig:amaterasu_flowchart}
\end{figure}

{\tt AMATERASU} computes the pseudo-equivalent-width (pEW) of a spectral line following equation \ref{eq:pEW} in a normalization independent way, by approximating the continuum level as the 75th percentile of the flux in a given window that is not encompassed by the spectral line, $F_0$, and the median step as $\delta\lambda$. 
The pEW uncertainties are estimated by error propagation,
\begin{equation}
    \sigma(\text{pEW}) = \frac{1}{F_0} \sqrt{\sum_i^N \left(\sigma^2_{F_{\lambda_i}} \delta\lambda^2 \right)},
\end{equation}
where $\sigma_{F_{\lambda_i}}$ are the photon noise errors in flux for pixel $i$. 
The errors on the continuum estimation are not taken into account. It then computes the pEW for a variety of central bandpasses, going from 0.1\,{\AA} up to a user defined width.

The input includes the line center, maximum bandpass window and a window that includes both the line and some continuum flux to compute the continuum. 
The flux is interpolated to this last window using the \texttt{specutils} package \citep{2024zndo..14042033E},with a step similar to the spectrum’s resolution (median step inside the window), aligning the spectrum pixels with bandpass edges. 
The maximum bandpass and continuum window can be given manually, as input, or automatically computed. 

In the latter, the spectra are coadded into a master spectrum, using the first spectrum as the common reference grid, in a similar fashion as described in Sect. \ref{section:section_2}.
The master spectrum is then smoothed with a moving average with $N = 2$, using the \texttt{convolve} function from the \texttt{numpy} package \citep{harris2020array}, which performs a discrete, linear convolution of two one-dimensional sequences. This is done to avoid errors when using the \texttt{find\_peaks} function from the \texttt{scipy} package \citep{Scipy2020} to find the absorption spectral lines, because \texttt{find\_peaks} may become trapped in local minima if the spectrum is too noisy,  without actually finding the spectral line.
The usefulness of this function lies in its quick estimation of the FWHM of the target spectral line, which is the closest line found by it in a threshold of 0.1\,{\AA}. 
The central bandpass window is a multiple (rounded) of the FWHM retrieved, by default 5, and the continuum window is 6 times that value (30 times the FWHM). 

\begin{figure*}[t!]
    \centering
    \includegraphics[width=\linewidth]{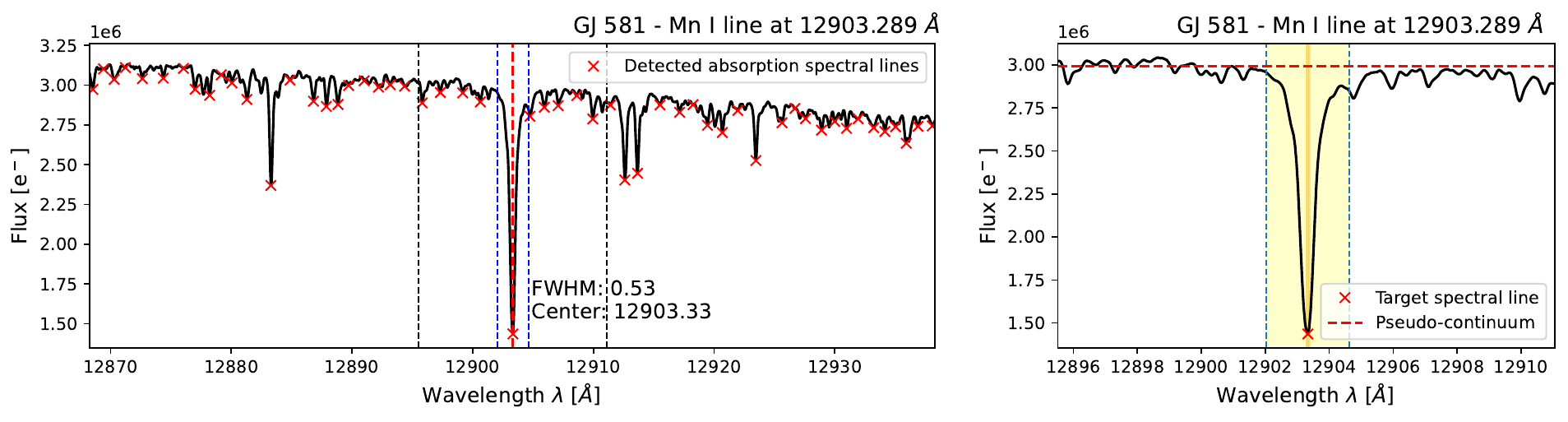}
    \caption{Illustrative example of {\tt AMATERASU}'s automatic windows definition for \ion{Mn}{i} $\lambda$12\,903\,{\AA} in a master spectrum of NIRPS observations of Gl 581.
    Left panel: absorption lines found in a portion of the spectral order containing the \ion{Mn}{i} line. The red dashed line indicates the input line wavelength, the blue dashed lines the maximum bandpass window and the black dashed lines the continuum window.
    Right panel: zoom into the continuum window, where the pseudo-continuum (horizontal red dashed line) is computed. The orange and yellow regions indicate the minimum and maximum central bandpass, 0.1\,{\AA} and 2.6\,{\AA}, respectively.}
    \label{fig:test_line_amaterasu}
\end{figure*}

Having retrieved a time series of pEWs measurements for a given central bandpass, {\tt AMATERASU} (optionally) cleans the data by applying a 3-$\sigma$ sequential clipping to both pEW and $\sigma$(pEW) and/or binning the data by night. 
Figure \ref{fig:amaterasu_flowchart} summarizes the steps performed by {\tt AMATERASU}.
Figure \ref{fig:test_line_amaterasu} shows an example of {\tt AMATERASU}'s automatic window definition for the \ion{Mn}{i} $\lambda$12\,903\,{\AA} in a master spectrum of NIRPS observations of Gl 581.

\subsection{Integrated features}

One of the key features of {\tt AMATERASU} is that the period estimation is integrated into the code, in the form of Generalized Lomb-Scargle (GLS) periodograms \citep{Zechmeister2009}. 
{\tt AMATERASU} runs GLS periodograms for all time-series and extracts the significant peaks -- the ones with a FAP under the user-specified threshold. 
If any of the significant peaks falls within a specified threshold of the input periods, the code warns the user and provides the corresponding period, FAP and central bandpass. 
The user can choose one of the predefined indices provided or test a new one. The tool accepts a list of input periods and a list of lines to analyze, as well as 1D or 2D spectra. 
To be more flexible with the instruments tested, the spectra have to be given in fixed array format, as well as a separate array with the dates of observations in BJD. The way this data is fetched is purely up to the user.
Besides GLS periodograms, {\tt AMATERASU} also has the ability to compute the Spearman rank correlation coefficient between the central bandpasses time-series and an input array (e.g., a known activity index like the CCF FWHM, or the RV time series).

To showcase {\tt AMATERASU}, we applied it to our NIRPS observations of Proxima, using the automatic windows and an input period of 85 days (similar to some literature $P_\text{rot}$ estimates), with a tolerance of 5 days, and a FAP threshold of 0.1\%. 
We used the eight spectral lines used to calibrate {\tt AMATERASU}'s parameters (see Fig. \ref{fig:prot_detection_comparison_ACTIN_AMATERASU}).
Table \ref{tab:amaterasu_test} summarizes our results. Despite the low number of successful central bandpasses, 85 days signal is present in all tested indices except \ion{Ti}{i} (c). We must note that, throughout our work, a period of 79 days was the most common one.

\begin{table*}[t!]
\centering
\caption{{\tt AMATERASU} results in NIRPS observations of Proxima, using eight NIR indices.}
\label{tab:amaterasu_test}
\begin{tabular}{lcccccc}
\hline \hline
\multirow{2}{*}{Line} & \multirow{2}{*}{\begin{tabular}[c]{@{}c@{}}Input $P$ \\ detected?\end{tabular}} & Max. $\Delta\lambda$         & \multirow{2}{*}{\begin{tabular}[c]{@{}c@{}}\# $\Delta\lambda$ with \\ detection\end{tabular}} & Optimal $\Delta \lambda$     & Period  & FAP              \\
                      &                                      & [{\AA}] &                                                    & [{\AA}] & [d] & [\%]         \\ \hline
\ion{Al}{i}    & Yes    & 5.3     & 3    & 0.3      & 80.3   & $4\times10^{-4}$ \\
\ion{Fe}{i} (b)               & Yes                                  & 6.5                          & 1                                                 & 0.1                          & 80.3   & $3\times10^{-5}$ \\
\ion{K}{i} (a)               & Yes                                  & 2.7                          & 2 & 0.1                         & 80.3    & $1\times10^{-12}$ \\
\ion{K}{i} (b)             & Yes                                  & 5.6                          & 2                                                  & 0.4                         & 83.0  & $1\times10^{-6}$ \\
\ion{K}{i} (c)              & Yes                                   & 7.5                         & 1                                                  & 0.3                            & 82.1       & $3\times10^{-5}$                \\
\ion{Mn}{i} (a)              & Yes                                  & 3.6                          & 3                                                 & 0.4                          & 80.3   & $8\times10^{-15}$ \\
\ion{Ti}{i} (b)              & Yes                                  & 2.0                          & 7                                                  & 0.9                          & 80.8   & $2\times10^{-4}$ \\
\ion{Ti}{i} (c)              & No                                  & 2.7                         & ...                                                  & ...                          & ...   & ... \\ \hline
\end{tabular}
\begin{minipage}{18cm}
\vspace{0.2cm}
\textbf{Notes.}
Max. $\Delta\lambda$ is the width of the central bandpass window, ``\# $\Delta\lambda$ with detection'' refers to the number of central bandpasses that detect the input period, and the optimal $\Delta\lambda$ is the central bandpass that detects it with the lowest FAP.
\end{minipage}
\end{table*}

\subsection{Outputs and constraints}

{\tt AMATERASU} has two output modes: ``standard'' and ``full''. The standard output is the fastest, as it only computes the pEW time-series and corresponding GLS periodograms, prints whether any of the periods is close to the input ones and saves, if wanted, a \texttt{.csv} file with the matching periods, and respective central bandpasses, and a \texttt{.csv} file with the 
correlations with the input array per bandpass. The full output allows saving all analysis data in a directory, including the time-series values, periodograms, correlations and auxiliary plots, and tables.

{\tt AMATERASU} was made with absorption lines in mind, as the automatic windows definition only works for symmetrical absorption lines. This means that lines with asymmetrical profiles, line-core emission, blends or resolved Zeeman splitting are not covered. 
A user that wants to use {\tt AMATERASU} in a spectral line with such perturbations must provide the central bandpass and continuum windows manually.
Additionally, when testing {\tt AMATERASU} we only used NIRPS data and part of the stars and NIR lines studied throughout this work. This was because the optical lines used, H$\alpha$ and \ion{Na}{i} D, often were seen in emission or with a lot of noise and NIR lines like Pa$\beta$ or the \ion{He}{i} triplet appeared severely blended or almost non-existent. 
However, Soldevilla et al. (in prep) were successful in applying {\tt AMATERASU} to the H$\alpha$ line in K giants spectra.

\end{document}